\documentclass[fleqn,usenatbib,useAMS]{mnras}

\usepackage{newtxtext,newtxmath}
\usepackage[T1]{fontenc}

\DeclareRobustCommand{\VAN}[3]{#2}
\let\VANthebibliography\thebibliography
\def\thebibliography{\DeclareRobustCommand{\VAN}[3]{##3}\VANthebibliography}

\usepackage{graphicx}	% Including figure files
\usepackage{amsmath}	% Advanced maths commands
\usepackage{hyperref}   % turn citations to clickable hyperlinks
\usepackage{booktabs}   % enable higher quality tables

\newcommand{\m}{\mathfrak{m}}
\newcommand{\M}{\mathfrak{M}}
\newcommand{\Abacus}{\texttt{Abacus} }
\newcommand{\Fig}[1]{Figure \ref{#1}}
\newcommand{\A}[1]{\ensuremath{\mathcal{A}_{\mathrm{#1}}}}
\newcommand{\B}[1]{\ensuremath{b_{\mathrm{#1}}}}

\newcommand{\hGpc}{\ensuremath{{h^{-1}\mathrm{Gpc}}}}

\newcommand{\hMpc}{\ensuremath{{h^{-1}\mathrm{Mpc}}}}

\newcommand{\hkpc}{\ensuremath{{h^{-1}\mathrm{kpc}}}}

\newcommand{\ihMpcC}{\ensuremath{{h^{3}{\mathrm{Mpc}}^{-3}}}}

\newcommand{\hMsun}{\ensuremath{h^{-1}{\mathrm{M}}_\odot}}

\newcommand{\tcool}{\ensuremath{t_{\mathrm{cool}}}}
\newcommand{\tff}{\ensuremath{t_{\mathrm{ff}}}}
\newcommand{\vrms}{\ensuremath{v_{\mathrm{rms}}}}
\newcommand{\vlim}{\ensuremath{v_{\mathrm{lim}}}}
\newcommand{\rhosys}{\ensuremath{{\rho}_{\mathrm{sys}}}}
\newcommand{\Nmin}{\ensuremath{N_{\mathrm{min}}}}
\newcommand{\about}{\ensuremath{\mathord{\sim}}}
\newcommand{\MapLog}{\texttt{MapLog}}

\title[Short title, max. 45 characters]{Efficient and Accurate Galaxy Catalogs with
Massless Aggregation Particles (MAPs)}

\author[A. C. Johnson et al.]{
Alexander C. Johnson,$^{1,2}$\thanks{E-mail: ajohnson3@g.harvard.edu}
Daniel J. Eisenstein,$^{2}$
\\
$^{1}$Department of Physics, Harvard University, Cambridge, MA 02138, USA\\
$^{2}$Harvard-Smithsonian Center for Astrophysics, 60 Garden St, Cambridge, MA 02138, USA\\
}

\date{Accepted XXX. Received YYY; in original form ZZZ}

\pubyear{2026}

\begin{document}
\label{firstpage}
\pagerange{\pageref{firstpage}--\pageref{lastpage}}
\maketitle

% Abstract of the paper
\begin{abstract}
    %The next decade will be a golden era for cosmology. 
    Modern state-of-the-art surveys will allow us to map the large-scale distribution of galaxies with high precision in vast volumes of the universe. 
    However, analysis of the data from these missions will depend on cosmological simulations that
    are free of the trans-halo ($\lesssim 2 \;\hMpc$) scale systematics of empirical models while remaining computationally tractable for simulation box sizes of order $\about 1 \;\hGpc$.
    To address these needs, we introduce Massless Aggregation Particles (MAPs). MAPs are massless tracer particles that begin with exactly the same initial conditions as dark matter (DM) in an N-body simulation, but are then able to inelastically collide. We show that by constructing proper phase-space criteria for these collisions, the tracer particles are able to follow the dense cores of halos where galaxies form and closely follow the subsequent merging and other processes of structure formation.  The resulting set of tracer particles provides a framework for efficiently generating mock galaxy catalogs that are accurate down to trans-halo scales, while also allowing a richer space of galaxy assignment models based on merger histories. We hope to ultimately use MAPs for analysis in surveys such as DESI. 
\end{abstract}

% Select between one and six entries from the list of approved keywords.
% Don't make up new ones.

%%%%%%%%%%%%%%%%%%%%%%%%%%%%%%%%%%%%%%%%%%%%%%%%%%

%%%%%%%%%%%%%%%%% BODY OF PAPER %%%%%%%%%%%%%%%%%%

\section{Introduction}

Simulating galaxy formation over large cosmological volumes is an important but highly non-trivial task. Galaxies form through complex baryonic processes that occur on localized, non-linear scales within dark matter halos. Naively, this implies that to accurately model the statistical distribution of galaxies below $\about 10\hMpc$, one must resolve both the non-linear gravitational collapse of matter over-densities and the hydrodynamical processes governing cold-gas collapse in these dense regions. Achieving this accurately across cosmologically relevant volumes is challenging because of the enormous span between the scales relevant for cosmology and those required for galaxy formation.

Hydrodynamical simulations attempt this from first principles, but it is difficult to simultaneously resolve cosmological and galactic scales, so they must rely on calibrated ``sub-grid'' prescriptions that inevitably affect the resulting galaxy formation model \citep{vogelsberger_cosmological_2019,rey_architects_2025,nobels_tests_2024,crain_eagle_2015}. Resolving small scales also requires fine spatial resolution, and the CFL condition then demands correspondingly smaller time-steps \citep{gnedin_enforcing_2018}. This makes them generally poorly suited to the very large ($\mathcal{O}(1) \;\;\hGpc$) volumes demanded by modern surveys \citep{navarro_simulations_1993}.

Due to these limitations, large cosmological volumes are typically simulated using gravity-only $N$-body methods. In such simulations, dark matter is represented by a set of $N$ particles whose trajectories evolve under their mutual gravitational interactions. Dark matter halos are then identified with a halo/subhalo-finding algorithm (e.g., Subfind \citealp{springel_populating_2001} or Rockstar \citealp{behroozi_rockstar_2013}), and galaxies are placed within halos using empirical models. These models populate halos by positing empirical relationships between halo properties and galaxy populations, with the Halo Occupation Distribution (HOD) framework being a foundational and widely used example \citep{ma_deriving_2000,seljak_analytic_2000,scoccimarro_how_2001,berlind_halo_2002,cooray_halo_2002,zheng_theoretical_2005,zheng_galaxy_2007}. Another common approach is subhalo abundance matching (SHAM) \citep{kravtsov_dark_2004,vale_linking_2004,conroy_modeling_2006,behroozi_comprehensive_2010}, which takes a population of subhalos identified with a subhalo-finding algorithm (e.g., VELOCIraptor \citealp{elahi_hunting_2019} or HBT+ \citealp{han_hbt_2018}), rank-orders the subhalos by a property such as peak mass or maximum circular velocity, and assigns galaxies by matching the observed galaxy abundance to the subhalo abundance. In either case, both the halo-finding and galaxy-assignment steps come with their own known systematics.

Halo- and subhalo-finding algorithms introduce systematic errors that propagate into the inferred two-point correlation function and, ultimately, bias cosmological inferences from survey data \citep{moreno_assessing_2025}. Configuration-space finders, which simply identify density peaks in the matter distribution, can struggle to separate objects that are close in space, such as during close pericenter passages or major mergers \citep{behroozi_major_2015}. Phase-space finders, which additionally use particle velocities to separate structures, can still fail to locate severely tidally distorted subhalos \citep{diemer_haunted_2023}. Failures in both cases persist even when the objects are sampled by many particles, so they are not simply a matter of resolution. History-space (time-based) finders avoid many of these problems by using information from earlier simulation outputs so that objects are identified when they are easiest to find, for example before they are accreted as satellites \citep{chandro-gomez_accuracy_2025}. However, this means they require a sufficient number of finely time-spaced outputs, which increases storage requirements and forces the output strategy to be fixed before the simulation is run. Moreover, because later catalogs depend on earlier ones, small errors in tracking can amplify over time. The empirical models built on these finders also introduce systematic errors of their own.

Empirical models start with a halo/subhalo catalog and then build a galaxy assignment model by adopting a parametrization that connects halo properties to galaxy populations; usually starting from the assumption that halo occupation depends solely on halo mass. However, hydrodynamical simulations have clearly shown that this ansatz fails to capture galaxy--halo connections accurately \citep[e.g.,][]{artale_impact_2018, zehavi_luminosity_2005, hadzhiyska_limitations_2020}, a discrepancy known as assembly bias. Assembly bias is often addressed by introducing additional parameters into HOD models \citep[see, e.g.,][]{hadzhiyska_extensions_2021,hearin_introducing_2016}, but as the number of parameters grows, these models become increasingly contrived and difficult to calibrate \citep[e.g.,][]{mao_beyond_2018}. Another widely used empirical approach is SHAM. While SHAM naturally places satellites at resolved subhalo locations, it correspondingly relies on the robust identification and survival of subhalos, which are subject to artificial disruption and resolution effects in $N$-body simulations. Moreover, like all empirical approaches it implicitly depends on the choice of halo-/subhalo- finding algorithm, and thus inherit its systematic limitations.

This paper introduces Massless Aggregation Particles (MAPs) as a novel \emph{on-the-fly} method that merges time-based (history-space) and phase-space techniques, designed to address these challenges. By following cores continuously through the $N$-body evolution rather than segmenting particles at individual snapshots, MAPs provide a computationally efficient framework for producing the accurate galaxy populations and merger histories needed to build mock galaxy catalogs capable of meeting the rigorous demands of next-generation cosmological analyses. The method is inspired by two ideas: core tracking and semi-analytic galaxy formation models.

Core tracking is an approach in which ``cores''---the dense inner regions of halos---serve as proxies for galaxy locations in dark matter--only simulations. Recent work has shown that core-tracking methods outperform traditional subhalo-based approaches \citep{vitorio_exploring_2025, diemer_haunted_2023, mansfield_symfind_2023, han_hbt_2018}. These methods are part of a broader trend toward history-based subhalo finding \citep{han_hbt_2018, diemer_haunted_2023, mansfield_symfind_2023}, in which information from earlier times is used to follow objects through epochs where an instantaneous, single-snapshot segmentation would fail. The key insight is that the stellar components of galaxies are dense enough to be unaffected by hydrodynamic forces and sparse enough to remain collisionless. As a result, once galaxies form, their bulk motions are primarily governed by gravity. This makes cores good tracers of galaxy trajectories \citep{korytov_modeling_2023}.

The second source of inspiration is semi-analytic galaxy formation models, e.g., \citep{kauffmann_formation_1993, cole_recipe_1994, somerville_semi-analytic_1999, somerville_physical_2015}. These models describe gas cooling, star formation, and feedback using simplified prescriptions that treat galaxies as spatially unresolved reservoirs. The central idea is that MAPs can be used to track the formation and evolution of halo cores, using principles from semi-analytic galaxy formation theory to guide choices in, e.g., accretion (i.e., which particles will be considered ``bound'' to the object) and merging (i.e., when two tracked MAPs should be able to combine). The formation model can then be extended into the post-processing of the MAP merger trees, which is where the final galaxy catalog is generated. 

The motivation is that sub-grid models are so influential in hydrodynamical simulations that one may instead focus on spatially averaged treatments. While originally based on stochastic halo merger trees, many recent implementations build upon merger trees from $N$-body simulations \citep[e.g.,][]{somerville_density_2025}. Such models depend directly on the quality of the underlying subhalo merger trees, and they commonly require tracking ``orphan'' galaxies whose subhalos have been disrupted or lost by the finder \citep{kitzbichler_calibration_2008, guo_numerical_2014}. A subhalo finder that supplies robust, persistent merger histories is therefore a natural foundation for semi-analytic galaxy modeling.

MAPs combine these two approaches by identifying halo cores and then determining their mass accretion, merging, and other evolution using prescriptions inspired by semi-analytic models. The fundamental idea is to add massless tracer particles to an $N$-body simulation and allow them to undergo perfectly inelastic collisions. With appropriate phase-space collision criteria, these particles first combine in halo cores and subsequently accrete and merge with each other in a manner that replicates galactic evolution. In this sense, the phase-space collision criteria play the role of a phase-space finder, while the persistence of each MAP through time plays the role of a history-based tracker, with no need to reconstruct histories from stored outputs after the fact. The resulting population of merged tracers, together with its merger trees and environmental histories, constitutes the MAP catalog from which the final galaxy catalog is generated.

The main data product supporting the mapping between MAPs and galaxies is the set of MAP merger trees. Throughout the simulation, we track the evolution of each MAP and build a merger tree that records not only its complete merger history, but also local estimates of the surrounding environment at every merge event and at regular time-slice intervals. These estimates include the local density, the velocity dispersion of the dark matter, and the MAP velocity relative to the dark matter. In this way, the merger history of the MAPs can be incorporated into the semi-analytic galaxy formation model that ultimately produces the final galaxy catalog. The MAPs themselves are therefore best viewed as tracers of galaxy formation sites and merger histories, while the mock galaxies are a downstream product of the semi-analytic model applied to the MAP merger trees.

This methodology offers several improvements over conventional techniques. First, by focusing on tracking halo cores, we never need to address the issues with full halo segmentations, and so avoid important trans-halo systematics (e.g., those arising from the splashback radius  \citealp{more_splashback_2015} and close halo separations). Because MAPs are identified at their formation sites and then followed in time, we also avoid the need to disentangle overlapping density peaks or tidally distorted structures in a single snapshot. Additionally, because MAPs are single condensed particles, they cannot lose ``mass'' once they have gained it, making them explicitly insensitive to the complicating effects of tidal disruption  \citep{diemer_haunted_2023}. This merged tracer core is also a more robust representation of the high-density peaks in the matter fluid, since it eliminates the shot noise that arises from sampling the underlying density field with a finite number of halo particles.

Second, the merger and environmental histories of MAPs are easy to track, which makes it possible to generate final galaxy catalogs that reproduce the characteristics of different target galaxy populations. Because the histories are accumulated during the simulation itself, they do not require finely spaced stored outputs.

Finally, MAPs are efficient. As we explain in \ref{sec:impl}, MAPs require only moderately more processing than a standard $N$-body simulation, and can therefore be scaled to very large volumes ($\mathcal{O}(1)\,\hGpc$) while retaining reasonable mass resolution ($\mathcal{O}(10^9)\,\hMsun$). This allows MAPs to produce galaxy catalogs with sufficient accuracy and volume to fit modern surveys. The efficiency has two sources: (1) only a small fraction of simulation particles ($\about$0.21--0.42\%) must be additionally tracked as MAPs, and (2) the extra processing required to compute tracer collisions is largely amortized by using a kernel density estimate of the local density, which is computed easily during the force calculation. This on-the-fly approach is an important part of what makes MAPs practical at large volumes. Together, these distinctions underpin the ability of MAPs to produce mock catalogs that improve upon modern approaches.

The remainder of this paper is organized as follows. Section~\ref{sec:maps} introduces the MAP formalism, describing the rules governing formation, accretion, and mergers, and the phase-space criteria used to implement them. Section~\ref{sec:impl} describes the implementation of MAPs in \Abacus, including the details of the FoF collision-finding algorithm and the hyper-parameter tuning procedure. Section~\ref{sec:results} presents the results of comparing MAPs to the TNG300 hydrodynamical simulation, beginning with an assessment of the MAP formation and evolution history, followed by comparisons of the halo occupation distribution, real-space and redshift-space correlation functions, and halo-scale clustering. Section~\ref{sec:results:assemblybias} demonstrates how the MAP merger history can be used to capture assembly bias effects. Finally, Section~\ref{sec:summary} summarizes the key results and outlines directions for future work, including flagship simulation runs and the integration of semi-analytic galaxy formation models with MAP merger trees.

\section{MAPs}
\label{sec:maps}
\subsection{Overview}
\label{sec:maps:overview}
MAPs are massless tracer particles that can undergo totally inelastic collisions within an N-body simulation. They are considered massless in the sense that they are not sources of gravity. However, each MAP carries a multiplicity, which refers to the number of constituent particles it represents. This multiplicity will be denoted using the fraktur symbols $\m$ or $\M$.

MAPs are initialized with the same conditions as the dark matter particles. Specifically, at the beginning of the simulation, a single MAP is placed ``on top of'' each dark matter particle. This initialization is recorded with a single bit in memory, which greatly reduces storage requirements since only newly formed MAPs need to be explicitly represented as distinct particles. We refer to these single-multiplicity MAPs as shadows, and the dark matter particle associated with each shadow as its ``parent'' particle. To complement this notation, we will use MAP from now on to refer exclusively to tracers with multiplicity greater than one---i.e., those formed through collisions. To summarize: ``shadow'' refers to an un-collided tracer that continues to follow its parent dark matter particle, while ``MAP'' refers to a higher-multiplicity tracer created as the result of a collision.

Collisions are assumed to be totally inelastic. Thus, in the center-of-mass frame, all the kinetic energy is dissipated while momentum is conserved. Consequently, when a set of particles collides, the resulting particle has (i) a multiplicity equal to the sum of the constituent multiplicities, (ii) a position at the original center of mass, and (iii) a velocity given by the multiplicity-weighted average of the original particle velocities. I.e.:
\begin{equation}
        \m_{\mathrm{new}} = \sum_i \m_i,\;\;
        \mathbf{x}_{\mathrm{new}} = \frac{\sum_i \m_i\mathbf{x}_i}{\m_{\mathrm{new}}}, \;\;
        \mathbf{v}_{\mathrm{new}} = \frac{\sum_i \m_i\mathbf{v}_i}{\m_{\mathrm{new}}}
\end{equation}
where $\m$ is the particle multiplicity. 
Under this construction, each collision results in a loss of kinetic energy proportional to the internal velocity dispersion of the participating particles. As a result, MAPs lose energy and settle toward the center of the gravitational potential, dynamically tracking the dense cores of halos in a manner similar to galaxies. The central idea is that MAPs can be used to track the formation and evolution of halo cores, using principles from semi-analytic galaxy formation theory to guide choices in, e.g., accretion (i.e., which particles will be considered ``bound'' to the object) and merging (i.e., when two tracked MAPs should be able to combine).

With an appropriate choice of phase-space criteria for collisions, MAPs can track halo cores representing realistic galaxy formation sites. These processes break down into three stages:
\begin{enumerate}
    \item \textbf{Formation.} This occurs when a group of dark matter particles first coalesce into a core, and their massless shadow particles are allowed to merge into a MAP, which represents the location of that core.
    \item \textbf{Accretion.} As gravity draws additional dark matter particles into the vicinity, the MAP interacts with the shadow particles it encounters and, ideally, grows in step with its host core. This process represents accretion, an important mass-gaining mechanism. This should reflect the particles that become ``bound'' to the object.
    \item \textbf{Merging.} MAPs encounter one another and should be able to merge under the right conditions.
\end{enumerate}
The goal is to construct collision criteria that accurately recreate each of these three aspects of evolution. The remainder of this section describes in detail the phase-space criteria used to achieve this.

\subsection{MAP Creation and Interaction Rules}
\label{sec:maps:overview:struc_form}
\subsubsection{Formation}
\label{sec:maps:overview:struc_form:formation}
MAP formation is designed to identify the location of halo cores, where galaxies form. In the real universe, structure formation begins with small over-densities in the matter distribution, seeded by a brief period of inflation. Over time, these over-densities are amplified by gravitational collapse and eventually form dark matter halos.  
The key point is that proto-galaxies form from localized regions of phase space that collapse into over-densities. That is, the Lagrangian separations between the particle elements that collect into proto-halos are small.

In the context of N-body simulations, this means that the dark matter particles that will eventually host proto-galaxies are close together in Lagrangian space. Modern N-body simulations typically generate initial conditions using Lagrangian perturbation theory (LPT), in which particles are assigned Lagrangian positions $\mathbf{q}$ and then displaced to positions $\mathbf{x}(\mathbf{q},t) = \mathbf{q} + \psi(\mathbf{q},t)$, where the displacement field $\psi(\mathbf{q},t)$ is obtained by solving the equation of motion for $\mathbf{x}$
to order $n$. The initial sampling of configuration space is often uniform, e.g., a cubic lattice, as is the case for \Abacus.\footnote{\Abacus is the N-body code we use for the MAP algorithm, described in Section~\ref{sec:impl:abacus}. Many of the algorithmic choices, including the techniques for MAP formation discussed in this section, are based on this particular simulation code.} In this case, each particle is assigned a PID corresponding to its three-dimensional index into the lattice: $\mathbf{p}=(p^i,p^j,p^k)$. The particles are then displaced as described above, such that the implied density field $\delta(\mathbf{x},t)$ matches the desired initial conditions. These fluctuations then evolve under the influence of gravity and cosmic expansion.

This suggests a simple algorithm for identifying cores: we search for clusters of particles that exceed a given density and size threshold and originate from localized regions of Lagrangian space. In addition to accurately capturing legitimate halo cores, this method is naturally robust against spurious identification of halos in dense regions where we do \emph{not} expect proto-galaxies to form, in particular the outskirts of very large halos at late times. The underlying idea is that legitimate proto-galaxies should not form from overdensities assembled from particles with large Lagrangian separations.

With this established, the question is how to encode the algorithm as a concrete set of rules for MAP formation. Recall that every dark matter particle in the simulation is initially followed by a single massless ``shadow'' particle, and that MAPs form from groups of shadow particles that are allowed to collide. The task is therefore to identify the groups of shadow particles that should merge into MAPs, such that this occurs at proto-galaxy formation sites. Following the discussion above, this can be achieved as follows:
\begin{enumerate}
    \item Use a standard FoF algorithm to identify groups of shadows that have formed halo cores.
    \item Apply a simultaneous FoF using the \textit{Lagrangian} separation between particles, to ensure that the final set of particles comes from a small volume in Lagrangian space. For \Abacus, the Lagrangian distance can be computed from the PIDs.
\end{enumerate}

The initial FoF requires a linking length $b$, which sets the over-density threshold for identifying halos at $\delta^* \about n_c/b^{3}$ where $n_c\about 0.65$ is a constant describing the critical density in 3D \citep{more_overdensity_2011}.

The simultaneous Lagrangian-space FoF requires computing the Lagrangian separation and choosing a linking length. The separations are computed from the PIDs, and particles are only allowed to percolate to nearest neighbors.\footnote{Recall that for a particle to be excluded from an FoF group, it must fail to link to every other particle. A particle therefore always has the chance to link to its closest neighbor, so to be excluded it must not be near any of its (Lagrangian) nearest neighbors.}

In addition to these rules, we impose a minimum particle number, $N_{\min}$, on each group in order to suppress spurious detections and limit the variance of the implicit density and temperature estimates derived from the FoF. That is, a candidate group of shadows must contain at least $N_{\min}$ particles to form a MAP.

In summary, as the simulation runs, we perform a spatial FoF with linking length $b$ to identify halos, and then run a Lagrangian-space FoF on these halos in which particles may only percolate to nearest neighbors, according to
\begin{equation}
    ||\mathbf{p}_1-\mathbf{p}_2||_{\infty}=\max_{\mu\in (i,j,k)}{|p^\mu_{1}-p_{2}^\mu|} \le 1,
\end{equation}
where $\mathbf{p_1}\;\text{and}\;\mathbf{p}_2$ are the PIDs. This ensures that we identify gravitationally enhanced over-densities in the initial conditions. If the size of the resulting group exceeds $N_{\min}$, it is allowed to form a MAP.

\subsubsection{Phase-Space FoF Formation Algorithm}
\label{sec:maps:overview:struc_form:formation_phasespace}
The previous section outlined how cores representing proto-galaxy formation sites can be identified from early dark matter halos arising from localized regions in Lagrangian space. However, it is not always easy (or possible) to access the Lagrangian separation between particles. Moreover, when we discuss MAP accretion in the next section, we will see that the mass that MAPs accrete should \textit{not} come from particles with small Lagrangian separation, and so we will have to devise a more generic method which can also motivate the proper technique for accretion. The answer to both of these problems is to perform a phase-space FoF using only positions and velocities. We will discuss this technique in this section. 

Recall that proto-galaxies form when groups of baryons falling into the potential minimum of dark matter halos have density and temperature such that they are able to undergo sufficiently rapid radiative cooling to collapse into stars \citep{barkana_beginning_2001,kauffmann_formation_1993}. Because we can assume that baryonic matter is very closely following the trajectory of dark matter, the positions and velocities of un-merged shadows serve as a local representation of the density and temperature of the baryonic matter and so selecting the correct criteria for collisions amounts to finding phase-space criteria that describe where radiative cooling is sufficiently rapid for gas collapse. A convenient way of expressing this requirement is by requiring that the cooling time be less than the free-fall time. I.e.:

\begin{equation}
    \tcool<\tff, \;\; 
    \tcool \propto \frac{T}{n_H \Lambda(T,n_H)},\;\;
    \tff \propto 1/\sqrt{\bar{\rho}_{sys}}
    \label{eq:tcool}
\end{equation}

The temperature $T$ can be mapped to the rms velocity of the forming group in question with $T=\frac{1}{2k_B}\m \vrms^2$. If the internal energy of the infalling gas is negligible compared to the virial temperature of the dark matter halo (a common, reasonable assumption), then this approximation holds well. Next, we must relate $\rhosys$ to $n_H$. It is reasonable to say that $\rhosys \propto n_H$, which is also an approximation we must accept given that we are doing a dark matter--only simulation. We therefore express the system density 
$\rhosys=M_pn_p\propto n_H$.
Taken together, the condition on the cooling time can be expressed as a relationship between the rms velocity and density of candidate MAP-formation groups:

\begin{equation}
    \frac{T}{n_H^{1/2}\Lambda(T,n_H)} \le \A{}
    \label{eq:form_cond}
\end{equation}

or equivalently:
\begin{equation}
    \frac{\vrms^2}{\rhosys^{\frac{1}{2}}\Lambda(\vrms,\rhosys)} \le \A{}
\end{equation}
\noindent where \A{} is the appropriate constant (which will be absorbed into a MAP hyper-parameter, as we will see later).

\begin{figure}
    \centering
    \includegraphics[width=0.45\textwidth]{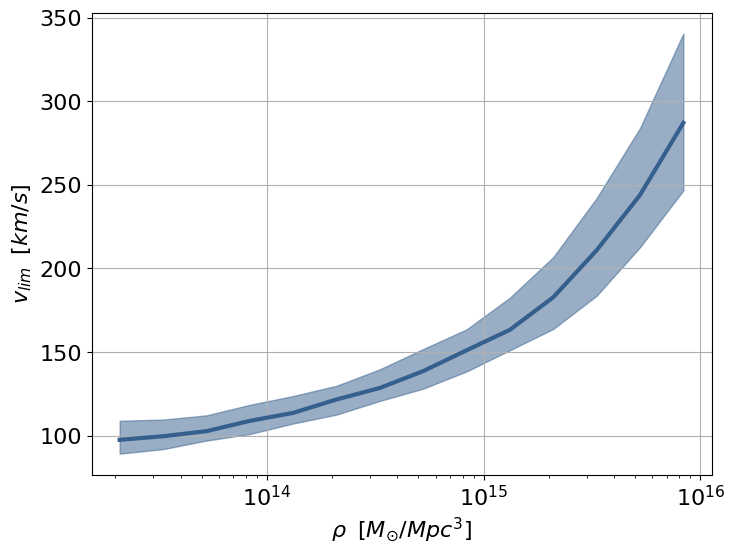}
    \caption{
    Curve describing parametric solution to Equation [\ref{eq:tcool}]. The curve gives an example of the maximum allowed $\vrms$ (synonymous with temperature) for a given density, assuming a particular choice of cooling function parameters. The spread shows the solution for $\pm25\%$ variations in the parameter \A{}.}
    \label{fig:tcool}
\end{figure}

These inequalities define a family of curves (parametrized by $\A{}$) that describe which regions of phase space support galaxy formation. The constant $\A{}$ captures the scaling between the cooling and free-fall times, our uncertainty in the mapping between $\rhosys$ and $n_H$, and our uncertainty in the mapping between temperature and velocity. Solving this equation shows that the valid galaxy-formation region is described by a curve in $\rhosys$--$\vrms$ space that gives the maximum allowed temperature at a given density for which cooling is sufficient to permit gas collapse. The right panel of \Fig{fig:tcool} shows a family of such curves for $\pm25\%$ variations in $\A{}$.
Indeed, it is worth noting that this equation is not intended to be a \textit{specific} physical model for MAP formation; rather, it is a parameterization of different ``subgrid'' models for identifying formation sites.
With this parameterization established, the next step would technically be to choose a cooling function and fit a relationship between density and temperature that describes the regions of phase space where galaxy formation is allowed to occur. However, we do not need to commit to a \textit{particular} cooling function. Instead, we introduce a hyper-parameter that parameterizes the choices of $\Lambda$, which can then be tuned. Fortunately, for small deviations this parameter is degenerate with the parameter \A{} described previously, so no additional hyper-parameter is actually required. This follows from the fact that, for the temperatures we care about ($\about10^6$--$10^8\,\text{K}$, where Bremsstrahlung cooling dominates), differences between cooling functions correspond to constant shifts in $\Lambda$ that can be absorbed into \A{}. Therefore \Fig{fig:tcool} is also showing the family of curves which could arise from different cooling functions. 

With that said, the next step is to pick a canonical cooling function and then make the parameterization described above. 
The cooling function used to do this was taken from \citet{ploeckinger_radiative_2020} and is shown in the left panel of Figure [\ref{fig:tcool}]. The metallicity is chosen to be that of primordial gas, with $Z\approx 10^{-3.5}Z_{\odot}$.
%Given this cooling function, the collision criteria described in Eq [\ref{eq:tcool}] describes a curve which gives the max allowed rms-velocity, $\vrms$ for a given density in the right panel of Figure [\ref{fig:tcool}].

Equation [\ref{eq:form_cond}] specifies the requirements on the relative velocities and positions of the shadow groups that can form MAPs. To identify shadow groups that satisfy this criterion in practice, we must conduct a computationally tractable search over all shadows. This is achieved using a phase-space FoF algorithm.  

The design of our phase-space FoF algorithm follows from understanding the properties of groups identified by FoF searches. An FoF search is usually performed with a linking length $b\bar{\ell}$, where $\bar{\ell}$ is the inter-particle spacing and $b$ is the linking-length parameter, and two particles are linked if $\Delta x\le b\bar{\ell}$. With this rule, FoF groups will form above a critical overdensity of $\delta\about n_c/b^3$. Therefore, we can enforce a relationship between temperature and density by doing a simultaneous FoF in position and velocity space. The position-space FoF is simple and can use the linking length $b$ with the condition $\Delta \mathbf{x} < b\bar{\ell}$. The velocity-space cut is then where the density--temperature relationship is enforced. If we make the velocity linking criteria:
$\Delta v < v_{lim}(\rho_{sys})$, then we will identify groups that have velocity dispersions satisfying: $\sigma < \mathcal{C} v_{lim}(\rho_{sys})$ where $\mathcal{C}$ is a constant.\footnote{This is a simple extension of the previously stated fact that the critical density for FoF percolation is $\delta^*=n_c/b^3$. When considering velocities the equivalent statement is that $\Phi > n_c/v_{lim}^3$ where $\Phi$ is the 3D velocity distribution function. Then recalling $\Phi\propto\sigma^{-3}$ this reduces to $\sigma<\mathcal{C}v_{lim}$ where $\mathcal{C}$ is a constant absorbing $n_c^{1/3}$ as well as the proportionality factor between $\Phi$ and $\sigma^{-3}$.}  
Since $\sigma^2\propto T$, this allows us to construct a function $v_{lim}(\rhosys)$ which enforces the temperature--density relationship described above. Additionally, $\mathcal{C}$ is also absorbed into the $\mathcal{A}$ described above. 

A final consideration is that in practice we do not have access to $\rhosys$, but only to $\Delta x$. We therefore make the approximation $\rhosys\about M_p/\Delta x^3$. Because $\Delta x$ is inversely related to the velocity cut, particles at large distances impose restrictive velocity cuts, while particles at small distances impose more inclusive ones. However, because of the nature of FoF, a particle must be compared with every other candidate before it can be excluded, and so it always has the opportunity to be compared with its closest neighbor (the least restrictive velocity threshold) before failing to be included in a group. The consequence is that the limiting comparison is always with a particle's nearest neighbor, which bears a more stable relationship to the actual local density.

Though naively expensive, this FoF can be performed efficiently by taking advantage of the $N^2$ near-field force calculation needed to compute gravitational forces. The details of the FoF implementation will be explained in \ref{sec:impl:abacus}. This approach motivates the treatment of accretion, which is described in the next section.

\subsubsection{Accretion}
Accretion rules are derived from the same phase-space FoF used in section \ref{sec:maps:overview:struc_form:formation_phasespace} but are adjusted to reflect ongoing mass gain in evolving environments, and the change in phase-space properties in the vicinity of a MAP which has resulted from a collision. In the real universe, accretion fundamentally follows from the same process as initial formation, which is radiative cooling. However, there are differences that arise from the time-evolution of accretion. There are two modes of accretion called ``cold'' and ``hot'' based on their mechanism. Cold mode accretion describes gas that is gravitationally attracted by a halo and is then cold enough to directly accrete onto galaxies without ever being shock heated to the virial temperature of the galaxy. This accounts for the majority of accretion in lower mass galaxies and the minority in larger mass galaxies. In hot mode accretion, infalling gas develops accretion shocks that grow to the virial radius and create atmospheres of hot gas that have to enter the galaxy after undergoing radiative cooling. (See, e.g., \citealp{van_de_voort_rates_2011,keres_how_2005} for descriptions.)

Because our collisions are totally inelastic we do not replicate any heating processes or analog of pressure and so cannot directly simulate cooling of hot atmospheres. However, we do not need to actually resolve the physics of the cooling flows; we merely need to approximate the total amount of gas that would end up in the galaxy. By tuning the temperature--density relationship in the collision criteria we can empirically set the amount of ``mass'' that gets accreted to match theoretical expectations. Consequently, we introduce a hyper-parameter $\A{accr}$ which can be used to tune the relationship between $\Delta x$ and $\Delta \text{v}$ in the FoF. However, we keep the spatial linking-length parameter $b$ the same, since conceptually we would like to be sensitive to the same density as in the case of formation. We also no longer impose a minimum group size, as this is no longer necessary in the vicinity of a formed MAP (which will generally accrete 1 particle at a time). Therefore, accretion events satisfy an FoF with parameters:
\begin{equation}
    \label{eq:accr}
    \begin{split}
        \Delta x &\le b\bar{\ell}\\
        \Delta v &\le \A{accr} \;\vlim(M_p /\Delta x^3)\\
    \end{split}
\end{equation}

With these rules we are able to generate MAPs with reasonable accretion histories and an accurate spatial distribution. However, the complications mentioned here imply that the MAP multiplicity has no simple interpretation as a stellar or dark matter mass. Both of these things are discussed in more detail in \ref{sec:results}. 

\subsubsection{Mergers}
The purpose of the MAP merger rules is to ensure that MAPs merge in a manner that approximates the behavior of real galaxies. In the physical universe, mergers occur when dark matter halos interact, and dynamical friction causes them to lose orbital energy and coalesce. Satellites embedded within these halos experience their own dynamical friction and subsequently merge within the combined system. Although MAPs themselves do not exert gravitational forces, they reside within highly overdense cores that do by construction. As a result, MAPs experience an effective dynamical friction through the gravitational wake of their host halos, enabling encounters and mergers. This framework allows us to define merger rules that reproduce galaxy merger events with reasonable fidelity. Nevertheless, important differences between MAPs and baryonic galaxies must be taken into account.

In particular, because MAPs are non-gravitating, their relative velocities and separations do not scale self-consistently at small distances as would be expected for mutually gravitating systems. To address this, our merger identification scheme consists of two components: (1) an empirically chosen impact parameter that identifies MAP pairs undergoing close encounters, and (2) a relative velocity threshold that distinguishes mergers from fly-by interactions.

The first component is a merging impact parameter, which can be calibrated empirically. The second component---a relative velocity threshold---is more subtle, as it should scale with the size (or mass) of the merging objects rather than remain constant. For real galaxies, a minimal condition for merger is that the system is gravitationally bound, implying
\begin{equation}
\Delta \text{v}\le \sqrt{2(m_1+m_2)G/\Delta x}
\end{equation}
This criterion can be further refined by introducing a multiplicative constant to account for internal binding energy and structural details.

However, as noted above, MAP velocities and separations do not follow this scaling at small separations because MAPs do not directly gravitate. In the simulation, MAPs experience the mutual gravitational influence of their host halos at large separations, but this force diminishes once their separation falls below the characteristic size of the halos. Consequently, their relative velocities cease to increase as separation decreases. This effect is further exacerbated by force softening, which is only a factor of $\about 2-3\times$ smaller than the merger impact parameter. As a result, the standard binding criterion based on $\Delta x$ is not appropriate.

To account for this, we replace $\Delta x$ with a constant reflecting the approximately fixed kinetic energy--separation relation of MAPs at small separations. We absorb this constant into a normalization parameter \A{merge} giving the final relation:
\begin{equation}
\Delta \text{v} \le \sqrt{\A{merge} 2(m_1+m_2)G}
\end{equation}
such that $\Delta v \propto M^{1/2}$. This scaling captures the expectation that more massive MAPs can merge at higher relative velocities. 

In addition to setting this binding energy scale, \A{merge} accounts for several other unresolved effects. First, this constant allows us to scale the implicit relationship between the binding energy and ``mass'' implied by our velocity threshold. Second, as discussed in the previous subsection, MAP multiplicity does not map directly onto a well-defined mass component and this constant can also tune that effect. Third, real galaxy mergers depend on structural properties (e.g., spatial extent and internal density profiles) that are not explicitly modeled here. All of these effects can be approximated with free constants that are all absorbed into \A{merge}, which is calibrated empirically (see Section~\ref{sec:impl:tuning}).

A further distinction between mergers and earlier processes such as formation or accretion lies in the relevant length scale. In those cases, a constant comoving linking length was appropriate, as the goal was to identify overdense structures across cosmic time. In contrast, mergers depend on the physical separation between objects. Therefore, the Friends-of-Friends (FoF) linking length---here interpreted as the merger impact parameter---must correspond to a fixed physical scale, which translates to a comoving length: $\B{merge,c} = (1+z)\B{merge,p}$, since the simulation operates in comoving coordinates.

This scaling cannot be extended to arbitrarily high redshift. First, the comoving impact parameter will eventually approach the mean interparticle spacing at a redshift $z_{\mathrm{cross}}=\bar{\ell}/\B{merge}-1$, leading to artificial percolation. Second, excessively large linking lengths produce large FoF groups, degrading computational performance. We therefore introduce a maximum comoving linking length, \B{max}, which sets the redshift beyond which the physical impact parameter is no longer scaled. We choose \B{max} such that the physical linking length is a constant factor greater than our softening length.\footnote{\Abacus uses a physical softening length which is capped at a max comoving distance. We make the merger impact parameter keep a constant relationship with this softening length, as the relationship between the merging impact parameter and softening is relevant. The softening length determines how close particles \textit{can} get and so merging at distances too close to the softening can affect the merger rate.} Practically, this means our physical merging length is exact up until $z=5$.  At higher redshifts, the resulting reduction in the effective impact parameter has negligible consequences, as verified empirically in section \ref{sec:impl:tuning}.

Thus, in summary, the specific merger criteria are:
\begin{equation}
    \label{eq:merg}
    \begin{split}
        \Delta x & \le \text{min}\big((1+z)\B{merge,p}, \B{max}\big) \;\;\text{comoving}\\
        \Delta \text{v} & \le \sqrt{\A{merge}2(\m_1+\m_2)G}
    \end{split}
\end{equation}
where $\A{merge}$ is a hyper-parameter which allows us to tune the $\Delta \text{v}-\Delta x$ relationship, $\B{merge,p}$ is the physical merger impact parameter, and $\B{max}$ is the maximum allowed comoving impact parameter.

\section{MAP Implementation} 
\label{sec:impl}
\subsection{\Abacus}
\label{sec:impl:abacus}
MAPs were implemented into \Abacus \citep{garrison_textttabacus_2021}, a high-performance N-body code designed for massive cosmological simulations with high force accuracy. Integration into the \Abacus framework was achieved by introducing an additional ``multiplicity'' field to the auxiliary structs used internally to store particle bookkeeping information. By manipulating this field and selectively adding or removing particles, we were able to implement MAPs with minimal additional memory usage.

To explain in more detail, recall that the simulation initially contains only shadows, which exactly trace their parent dark matter particles, as discussed in Section \ref{sec:maps:overview}. This is efficiently represented by starting the simulation with only the dark matter particles, while recording the presence of shadows implicitly by setting the multiplicity field of each particle's auxiliary struct to ``1.'' This serves as a flag indicating that the particle is still accompanied by a shadow. As the simulation evolves, when dark matter particles and their associated shadows meet the conditions to form a higher-multiplicity MAP, the multiplicity fields of the corresponding dark matter particles are set to ``0,'' signaling that they no longer host shadows. A new particle is then introduced into the simulation, with a multiplicity equal to the sum of the contributing shadows. The particle identification number (PID) of this new MAP is chosen randomly from the contributing shadows, with preference given to particles that belong to any designated subsample when \Abacus is configured to output only a subset of particles.

When MAPs merge, the resulting MAP inherits the PID of the largest MAP involved in the merger. When a MAP accretes an additional particle, the resulting MAP simply retains the PID of the higher-multiplicity participant. 
This implementation therefore introduces the minimal possible number of new particles into the simulation, ensuring the least impact on memory usage and force calculations. Empirically, we find that the peak number of total particles (MAPs + dark matter) at any given time is only a fraction of a percent ($0.21$--$0.42\%$) higher than the original dark matter count, indicating that the effect of MAPs on gravitational force calculations and memory is minimal. 

Another consideration for mergers is how they impact output products in simulations. The main output product for simulations with MAPs is the merger trees of the MAPs. 

\Abacus maintains a persistent \MapLog{} for every MAP, encoding its full formation, merger, and environmental history as a binary tree\footnote{If arbitrary mergers are allowed, the resulting merger tree will not be strictly binary (although it will mostly be) and so will be difficult to construct and store in parallel for a huge number of particles. To this end we enforce that mergers are binary (i.e. two at a time) under the pretense that any mergers that should happen will do so eventually because of the time-step size. Empirically we find that this is the case. }. Each node in the tree is a compact 24-byte record tagged with one of four event types: formation (the MAP's birth, tagging its originating particle ID), merger (recording the multiplicity of the absorbed secondary), time-slice output, or light-cone crossing. Every non-formation node stores the MAP's position, velocity, multiplicity, and its local environment---the ambient dark matter density, velocity dispersion, and velocity relative to the local mean flow, computed from the same on-the-fly kernel density estimate used by the group finder. The tree structure follows directly from the merger history: logs are built by prepending, so a single unbroken branch runs from the most recent epoch back to formation, and at each merger the smaller progenitor's entire log is spliced in behind a merger node while the larger progenitor's branch remains contiguous. This guarantees that the dominant (most massive) branch of any MAP can always be read as a simple sequential scan, without stack-based tree traversal, while each epoch node additionally stores the length of its subtree so that any past time-slice or light-cone snapshot can be located and consumed independently of the rest of the log. Logs accumulate over the full simulation and are flushed to disk only once, at the final timestep, yielding a single compact file per rank that encodes the complete merger and environmental history of every MAP without duplicating shared ancestry across epochs---a data product that compresses to only a few bytes per dark matter particle for the entire MAP population.

A final consideration is the execution of the FoF search required to identify collisions. \Abacus splits gravitational force computation into a near-field component, evaluated by direct $1/r^2$ summation, and a far-field component, computed using a static multipole mesh method that performs a convolution over multipoles. The direct $N^2$ near-field calculation is executed on GPUs, which also provides an opportunity to incorporate a kernel density estimate that substantially accelerates the MAP FoF calculation. Specifically, while evaluating the $N^2$ interactions, the GPU simultaneously records a neighbor count using a kernel with bandwidth equal to the maximum spatial linking length of the MAP FoF. This ensures that the local density estimate is nonzero only when another MAP lies within the linking length of the MAP under consideration. As a result, the vast majority of MAPs with no neighbors can be discarded early, significantly reducing the computational burden of the FoF step.

We find empirically that the MAP FoF calculation creates a manageable increase in the total runtime, which is comparable to the baseline \Abacus performance without MAPs. Further details on the performance of this implementation are provided in Section \ref{sec:results}.  

\subsection{Parameter Tuning}
\label{sec:impl:tuning}
The previous two sections have described the theoretical rules for MAP formation as well as the concrete implementation in \Abacus. The remaining task is to understand the hyper-parameters of our MAP model. 
As mentioned earlier, the hyper-parameters describe different ``sub-grid'' models and affect the formation and final properties of MAPs. In this section we discuss in detail the effect of each hyper-parameter and how they affect the final MAP distributions. The hyper-parameters were studied by running a number of test simulations while varying the indicated hyper-parameters to observe the impact on key evaluation metrics. The initial conditions came from the 64$\times$ down-sampled dark matter only simulations of TNG300 (described in section \ref{sec:results}). 
All tests shown are varied around default parameter values of:
\begin{equation}
    \begin{split}
      &\Nmin{}& = &\;\;20\\
       & b & = &\;\;0.18\\ %0.12
        &\A{accr} & = &\;\;0.5\\ %1.3
        &\B{merge,p} & = &\;\;20 \;\;\hkpc\\
        &\A{merge} & = & \;\; 21\\ %57.7
    \end{split}
    \label{eq:default_params}
\end{equation}
as indicated. It is important to note that these are not ``canonical'' choices of these parameters but instead consistent choices used for testing of the hyper-parameter values. These are the same values used later for the TNG300 comparison in section \ref{sec:results}. Table \ref{tab:hyperparameters} summarizes the hyper-parameters which will each be discussed in detail in the following sections. 

\begin{table}
    \centering
    \caption{Summary of MAP hyper-parameters and their physical effects.}
    \label{tab:hyperparameters}
    \begin{tabular}{llp{0.54\linewidth}}
        \toprule
        Parameter & Default Value & Physical Effect \\
        \midrule
        $N_{\rm min}$ & 20 & Minimum number of shadows required to form a MAP. Controls the smallest formation events tracked; used to prevent spurious formation events. Primarily affects the abundance of low-multiplicity MAPs with small effect on the clustering.  \\[6pt]
        \midrule
        \B{} & 0.18 & Comoving spatial linking length for formation and accretion, in units of the mean inter-particle spacing. Sets the critical overdensity threshold ($\delta \about n_c/b^3$) at which MAPs form and accrete; smaller \B{} leads to smaller and less numerous MAPs with a higher bias. This affects the clustering, mostly in the one-halo term.\\[6pt]
        \midrule
        $b_{\rm merge,p}$ & $20\,h^{-1}\,\rm kpc$ & Merger impact parameter in proper units. Sets the maximum physical separation at which two MAPs can merge; directly controls the merger rate and significantly affects clustering. Also affects the ratio of small to large MAPs. \\[6pt]
        \midrule
        $\mathcal{A}_{\rm accr}$ & 0.5 & Velocity threshold parameter for MAP accretion. Tunes the temperature--density relationship governing which shadows can be accreted onto an existing MAP. Affects the size of MAPs (stronger accretion leads to larger MAPs) and has a small effect on the clustering. Also affects the size of the population of small MAPs; weaker accretion leaves particles to form more small MAPs. \\[6pt]
        \midrule
        $\mathcal{A}_{\rm merge}$ & 21 & Merger velocity normalization. Scales the relative-velocity threshold for mergers as a function of MAP multiplicity, effectively tuning the binding energy criterion; controls the merger rate within halos, which significantly affects the clustering. Also changes the ratio of large to small MAPs.\\
        \bottomrule
    \end{tabular}
\end{table}

\begin{figure}
    \centering
    \includegraphics[width=0.95
    \linewidth]{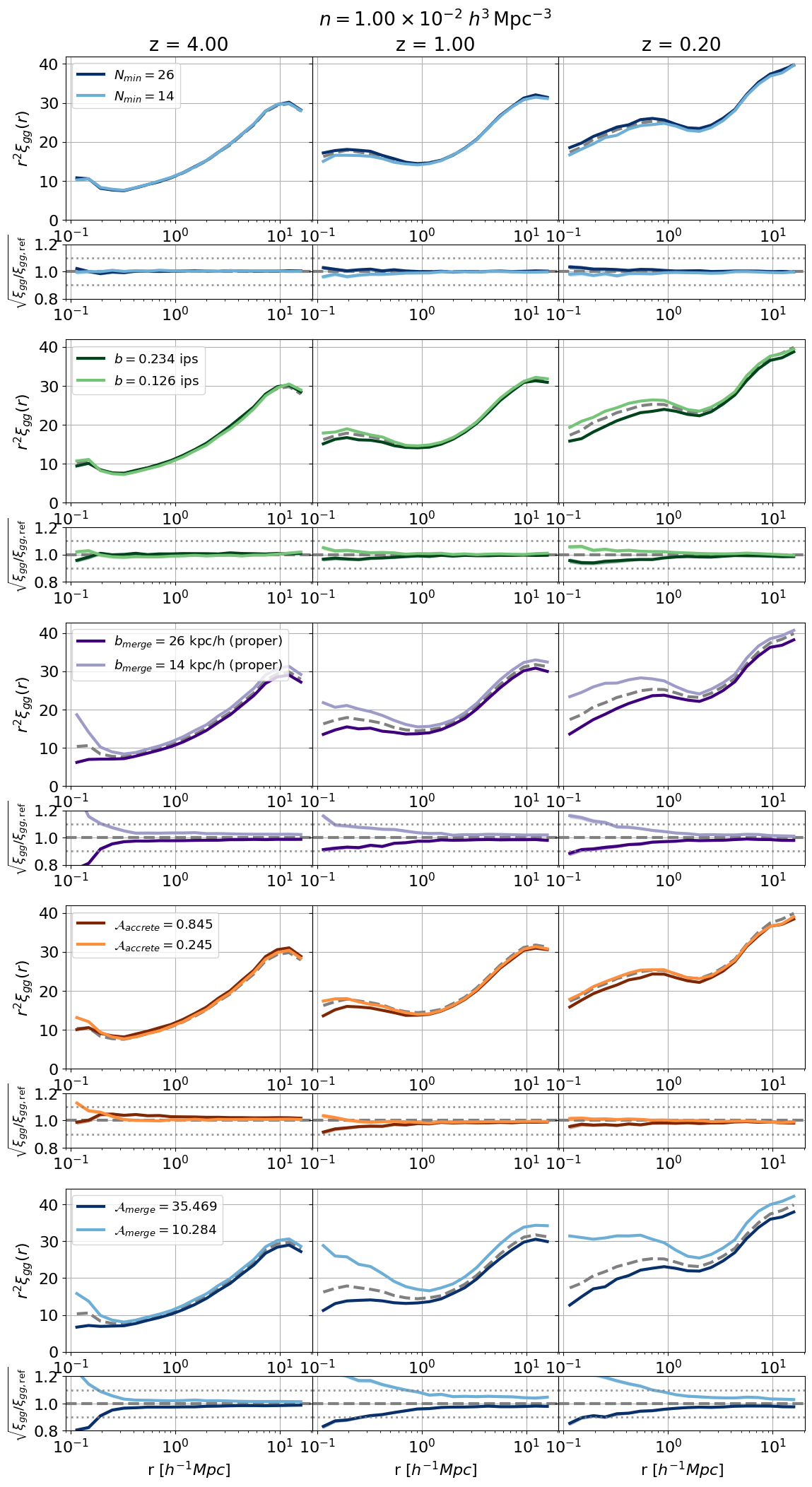}
    \caption{Comparison of the auto-correlation functions at $z=[4,1,0.2]$ for varying values of the hyper-parameters. For each parameter the larger top panel shows the auto-correlation and the smaller bottom panel shows the bias (defined as $\sqrt{\xi_{gg}/\xi_{gg,ref}}$). In all cases, a minimum multiplicity threshold was applied to enforce a MAP abundance of $n=1\times 10^{-2}\,\ihMpcC$ in the samples used to calculate these statistics. 
    }
    \label{fig:param_comp_xi}
\end{figure}

\begin{figure}
    \centering
    \includegraphics[width=1\linewidth]{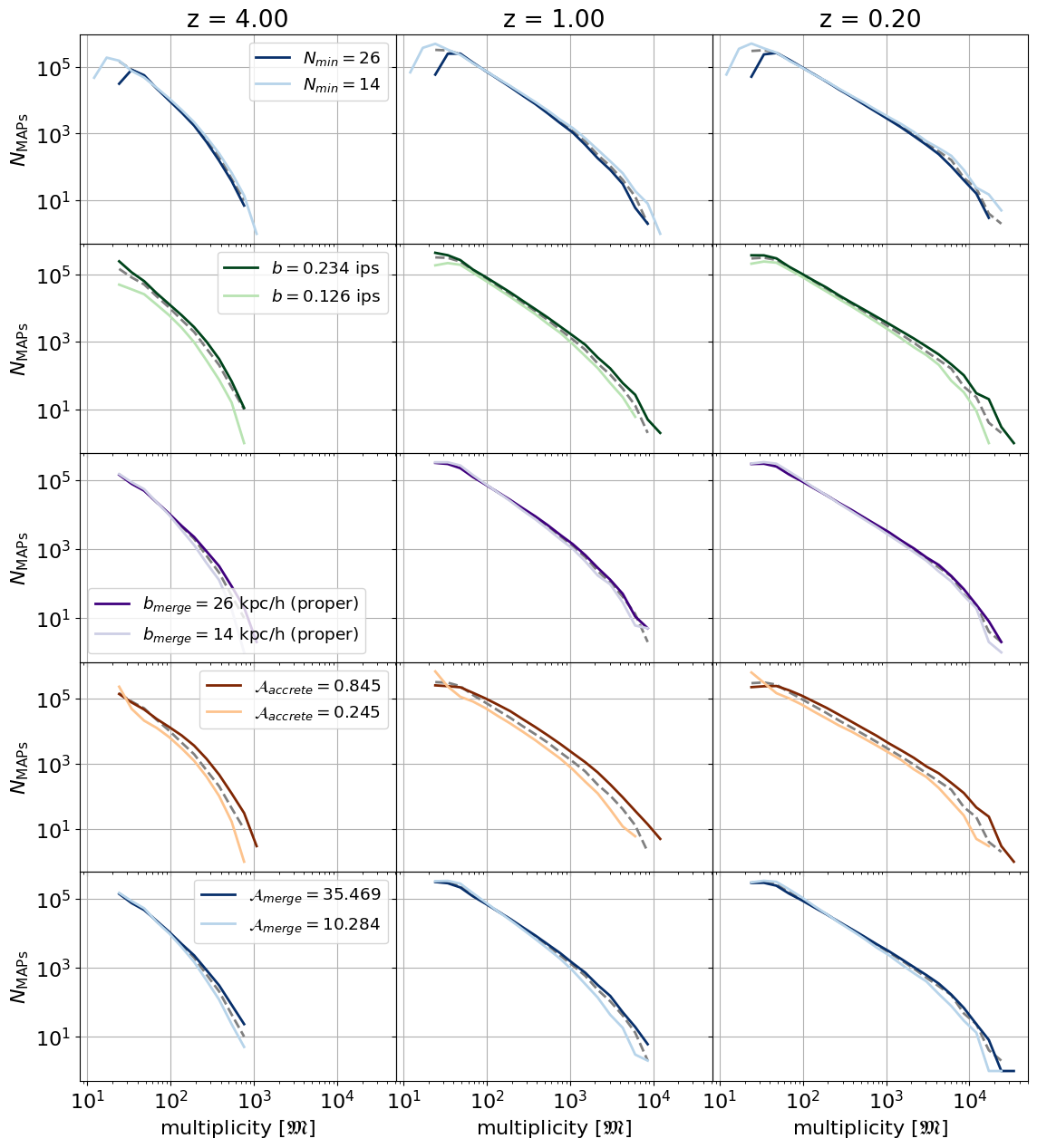} 
    \caption{Comparison of the MAP multiplicity functions at redshifts $z=[4,1,0.2]$ for varying values of the hyper-parameters. Each curve shows the un-normalized histogram of the MAP multiplicities for the indicated simulation. There were no multiplicity cut-offs used to enforce any particular abundance. }
    \label{fig:param_comp_M}
\end{figure}

\subsubsection{Minimum galaxy size: \Nmin{}}
One of the simplest parameters to understand and set is the minimum galaxy size, \Nmin{}, which controls the minimum number of particles a MAP must contain in order to form. The intent of this parameter is to suppress small, sporadic formation events and to ensure more convergent estimates of implicit properties of the forming groups, such as density and temperature. In this sense it is not a ``proper'' hyper-parameter because it is not parameterizing some physical process; it is instead describing a choice for what we count as valid cores where MAPs can form. I.e. it is describing a selection function. However, as we will see, \Nmin{} can affect the physical evolution of MAPs given our formation model. 

We can derive an order-of-magnitude estimate for a proper value for \Nmin{} by considering how overdensities form and are represented in $N$-body simulations. Halos and subhalos form from $\mathcal{O}(1)$ fluctuations in $\delta(\mathbf{x})$ on sub-$\hMpc$ scales. Under the assumption that the noise from discrete particle sampling is Poisson (i.e.\ with variance $1/N$), we would like \Nmin{} to be $\mathcal{O}(10)$, so that the sampling noise is at least one order of magnitude below the intrinsic variance in the overdensity field. At the same time, we do not want \Nmin{} to be too large, as this would be an inefficient use of resolution; once we obtain stable results, increasing the minimum formation size any higher is merely eliminating the opportunity to probe smaller structures. Moreover, a large value of \Nmin{} is computationally less efficient. Formation groups which fail to surpass the \Nmin{} formation threshold still must be re-processed every time step until the group is able to form. This is more computational work than identifying collisions for the coalesced MAP post formation. Therefore, delaying MAP formation can degrade the performance of the collision processing. Thus, the goal is to identify MAPs as soon as they can be stably identified. This means selecting a value for \Nmin{} that is at the lower end of the stable range. An empirical fit to match the MAP clustering to TNG300-3 gave a stable value of $\Nmin{}=20$. Figures~\ref{fig:param_comp_xi} and \ref{fig:param_comp_M} show empirical results for varying \Nmin{} by $\pm30\%$ around this value.

Figure~\ref{fig:param_comp_M} shows the MAP multiplicity functions for varying values of \Nmin{}. The different values agree well over the vast majority of the multiplicity range but diverge slightly at both tails of the distribution. The overall trend is consistent: raising \Nmin{} decreases the number of MAPs at both ends of the distribution, i.e., there are fewer small and fewer large MAPs. As a result, both the total number of MAPs and the total MAP mass decrease as \Nmin{} increases, and vice versa. 
Naively, one would not expect this behavior. As long as \Nmin{} is large enough to identify stable objects, the same particles should ultimately end up in a given MAP regardless of the path they take: either a single large formation event at a later time (large \Nmin{}), or a smaller, earlier formation event followed by accretion and merging (small \Nmin{}). However, because our simulation cannot model cooling explicitly, the situation is more subtle. When particles collide in a formation event, there is a form of ``cooling'' from the loss of kinetic energy associated with the velocity dispersion of the group, and the resulting ``cooled'' particles can then merge with a given MAP. If \Nmin{} were larger and those same particles did not form a group, but instead tried to accrete directly onto the same MAP, they would do so without any such ``cooling.'' This creates an inherent distinction between particles that enter a MAP through formation and merging and those that enter through accretion: in one case the particles have cooled, and in the other they have not. There is no reason to expect that tuning the parameters to make these two channels roughly equivalent would be correct.

The appropriate way to handle this is to choose hyper-parameters that produce a robust distinction between genuine overdensity cores that should grow into MAPs and the surrounding ``clouds'' of particles that should enter only through accretion. This can be achieved by (1) ensuring that \Nmin{} is sufficiently large and (2) ensuring that formation particles come from a small volume of Lagrangian space (as described in Section~\ref{sec:maps:overview:struc_form:formation}).

We find empirically that $\Nmin{}=20$ is consistent with these goals. The first panel of \Fig{fig:param_comp_xi} shows the variations in the correlation function resulting from varying \Nmin{}. The impact on clustering is very small. There is a small increase in clustering in the one-halo term for the higher value of \Nmin{} at late times. This likely reflects the fact that a larger \Nmin{} makes it slightly harder for objects to form, and so the bias slightly increases. 

In summary, \Nmin{} mainly controls the number of small and large MAPs, with a small impact on clustering.

\subsubsection{Formation/Accretion linking-length: \B{}}
The linking length \B{} sets the density threshold at which MAPs can form or accrete shadow particles, and it affects MAP properties in two ways.

First, \B{} affects the clustering bias: a higher threshold selects rarer peaks and therefore more strongly biased objects. Accordingly, in the $z=0.2$ panel of \Fig{fig:param_comp_xi}, decreasing \B{} (i.e., raising the overdensity threshold) increases the bias. However, the effect is relatively modest. This insensitivity arises because once a MAP forms, it effectively ``clears out'' its local environment, increasing the typical spacing between the MAP and surrounding tracers. The tracer density profile then no longer straddles the percolation density implied by the FoF threshold, so subsequent evolution is insensitive to \B{}.

Second, \B{} affects MAP masses. Because it sets the overdensity threshold, it controls how much matter in a given overdensity can contribute to a MAP. Varying \B{} therefore produces an offset in the MAP multiplicity function, with a more pronounced effect at higher multiplicities (\Fig{fig:param_comp_M}). Increasing \B{} lowers the threshold and makes MAPs larger and more numerous, while lowering \B{} does the opposite.

In summary, \B{} mildly affects the clustering at late times (mostly in the one-halo term), while noticeably rescaling the MAP multiplicity function by changing how much matter is allowed to form MAPs.

\subsubsection{Merging impact parameter: \B{merge,p}}
The merging impact parameter $\B{merge,p}$ controls the physical separation at which MAPs can merge, and therefore directly regulates the merger rate. It represents the distance within which galaxies are assumed to have experienced sufficient dynamical friction to make merging likely. When $\B{merge,p}$ is smaller, fewer mergers occur and more MAPs survive in the vicinity of high-density regions. This tends to increase the bias of the MAP distribution relative to the dark matter, and in particular enhances the bias in the one-halo term of the auto-correlation function. The third panel of \Fig{fig:param_comp_xi} shows the auto-correlations of MAPs from two simulations with the indicated values of $\B{merge,p}$. We indeed see that the simulation with the smaller merging impact parameter ($\B{merge,p}=14\;h^{-1}\mathrm{kpc}$) has a higher bias. Moreover, this effect is particularly pronounced in the one-halo term, where differences in the intra-halo merger rate are most directly felt. \B{merge} is therefore an important parameter to tune correctly to recover the proper clustering for astrophysical simulations.

This parameter also changes the shape of the MAP multiplicity function. A larger merger impact parameter allows more mergers, which enables lower-mass MAPs to join into higher-mass ones. This lowers the number of small MAPs and raises the number of high-mass ones. This appears as a ``tilt'' in the multiplicity function, as shown in the third panel of \Fig{fig:param_comp_M}.

In summary, changing the value of $\B{merge,p}$ will directly change the merger rate, which will in turn alter the bias of the correlation functions, with the effect being particularly pronounced in the one-halo term at subhalo scales. It will also change the power law of the MAP multiplicity function.

\subsubsection{Accretion Velocity Parameter: \A{accr}}
\A{accr} controls the temperature of accreting particles, and therefore which particles in the environment can join a MAP. Accretion is an important mass-gaining mechanism, so this parameter affects the MAP multiplicities. When hotter particles are allowed to accrete, MAP masses increase noticeably, while the clustering decreases because MAP positions can be shifted more by the spatial averaging over more particles. However, this effect on the clustering is small. \Fig{fig:param_comp_xi} shows this clearly. At low redshift ($z=0.2$), there is a small increase in the clustering, mostly in the one-halo term, for the smaller value of \A{accr}. 

Accretion also changes the shape of the MAP multiplicity function. When accretion is weak, particles that fail to accrete onto existing MAPs are left to form small MAPs of their own, so a smaller \A{accr} increases the number of small MAPs. This is visible in the 4th row of \Fig{fig:param_comp_M}; the multiplicity function becomes greater for smaller values of \A{accr} for the smallest MAPs. 

In summary, \A{accr} controls the temperature of accreting particles, which has a small effect on the clustering and a noticeable effect on the MAP multiplicities, including the number of small MAPs.

\subsubsection{Merger velocity parameter:  \A{merge}}
$\A{merge}$ controls the effective binding energy of MAPs as a function of their multiplicity. It implicitly averages over unknown details of the structural properties that drive merging behavior, as well as over the uncertainty in the MAP multiplicity--mass relation. This allows us to account for mass-dependent attributes of MAPs that affect their merger behavior; however, because $\A{merge}$ is a constant, we are at best averaging over these effects. Nonetheless, when tuned to a desired galaxy population, it allows the MAP algorithm to reproduce reasonable merger behavior.

With less bound objects (smaller $\A{merge}$), fewer mergers occur and the clustering at the one-halo scale increases, appearing as a noticeable increase in the bias of the MAP auto-correlation function. The fifth panel of \Fig{fig:param_comp_xi} shows this effect. 

As discussed earlier for \B{merge}, this parameter also changes the shape of the MAP multiplicity function. Changing the parameter ``tilts'' the shape of the MAP multiplicity function because it allows more small-mass MAPs to merge into large-mass ones. For \A{merge}, this effect seems more pronounced than it did for \B{merge}. 

In summary, $\A{merge}$ affects the merger rate of MAPs within halos by modifying the relationship between MAP mass and binding energy. This appears as a shift in the clustering of MAPs, mostly in the one-halo term of the correlation function. It also ``tilts'' the MAP multiplicity function by changing the number of large and small objects.

\subsection{Performance Considerations}
\label{sec:impl:performance}
The final consideration for the MAP implementation is the additional computational load it creates and its impact on the performance of \Abacus. Code performance depends on the specifics of the hardware and on how well the code exploits it, so there are no universal claims that can be made about how MAPs affect \Abacus performance; the answer depends on the particular system and implementation. There are, however, two general efficiencies of MAPs that can be discussed independently of these concrete details.

The first is that the number of MAPs in a simulation is actually quite modest, so there are very few additional particles as a result of this technique. This means that all the added aspects of processing associated with MAPs, including loading, force computation, and storage, are naturally not large.

The second is that the additional phase-space FoF required to identify collisions (described in Section~\ref{sec:maps:overview:struc_form}) can be mitigated as described in Section~\ref{sec:impl:abacus}, but it is nonetheless important to understand. We examine both considerations in the remainder of this section.

\begin{figure}
    \centering
    \includegraphics[width=0.95\linewidth]{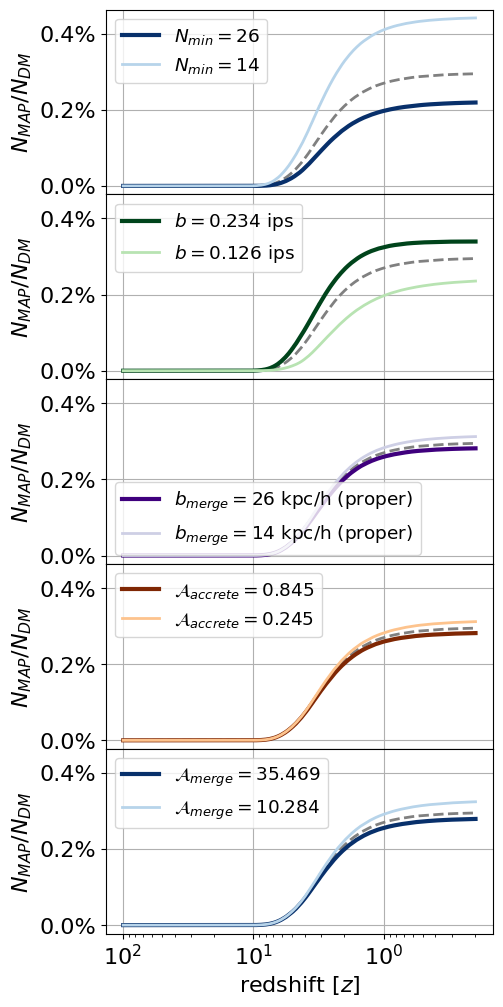}
    \caption{Number of MAPs in each simulation as a function of redshift for simulations with the indicated hyper-parameter values. The number of MAPs is quoted as a percentage of the total number of dark matter particles (i.e. the native number of particles in the simulation). Note that the actual number of MAPs is quite modest across all hyper-parameter choices and at all time. This demonstrates that the additional near-field force computations, storage space, memory reads, etc. required for the additional MAPs are negligible and so these aspects of the simulation are unaffected by the presence of MAPs. These results also demonstrate how MAPs are a very efficient representation of the clustering of galaxies in a simulation.}
    \label{fig:Nmap_vs_z}
\end{figure}

The first consideration is the number of additional MAPs created as a function of time, which allows us to constrain the additional processing introduced by MAPs. Figure~\ref{fig:Nmap_vs_z} shows the number of MAPs in each simulation---expressed as a percentage of the original number of dark matter particles---as a function of time for the indicated hyper-parameter choices.
 
We can clearly see that there are \textit{very} few additional MAPs compared to the original number of simulation particles, increasing the total particle count by only $\about 0.21\%$--$0.42\%$. 
]This highlights a key efficiency of the MAP method: the MAP representation of the clustering information is very compact, yielding a highly efficient output product.

It is also important to consider the additional processing required to identify collisions (formation, accretion, and mergers) between MAPs. There are two aspects to this collision-finding procedure. The first is a ``level zero'' (L0) spatial FoF, which identifies all candidate particles for subsequent MAP processing (where the formation, accretion, and merger FoF algorithms are run). This FoF must use the largest linking length of any of the sub-FoFs, and so tends to find extraneous particles---particularly shadows---which increases computation time. The second aspect is the collision-finding algorithm itself, where formation, accretion, and merger events are identified.
\Abacus is designed to efficiently perform both of these tasks, as we now describe in more detail.

The primary concern for the L0-FoF is to reduce the number of particles that must be considered. \Abacus is designed to run on very large simulations and in principle the L0-FoF would need to be run on every simulation particle; which would be inefficient. This is addressed by using a kernel density estimate (KDE) during the near-field force computation. As described in Section~\ref{sec:impl:abacus}, \Abacus resolves near-field gravitational forces via direct $\mathcal{O}(N^2)$ summation over all particles. This provides an opportunity to compute a KDE around each particle, with the kernel radius set to the maximum linking length of the FoF. A particle then needs to be considered for the FoF only if its KDE value is greater than zero, i.e.\ if at least one other particle lies within the FoF linking-length distance. This \textit{significantly} reduces the number of particles entering the L0-FoF.

\begin{figure}
    \centering
    \includegraphics[width=0.85\linewidth]{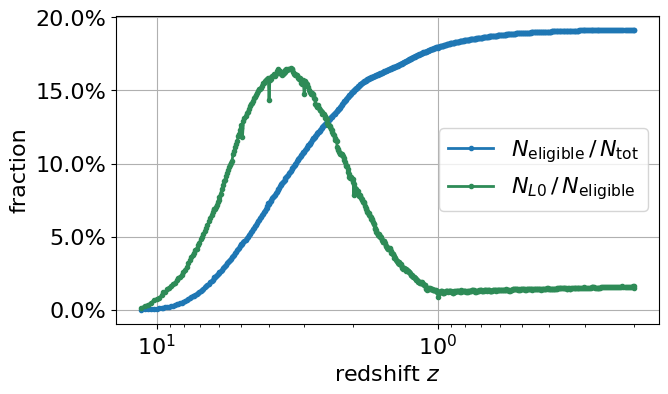}
    \caption{The blue line shows the fraction of simulation particles eligible for the L0 FoF, while the green line shows the fraction of those eligible particles that end up in valid groups. The steady rise in the eligible fraction over time reflects the growth of structure. The green curve is consistent with this interpretation: the fraction of eligible particles that end up in a valid group also increases with time, peaking at $z\about3.5$, shortly before MAP formation reaches its maximum. After this peak the fraction declines, as MAP formation winds down and the formation rate decreases. At later times, hot clouds of particles that are unable to condense linger in dense, hot clusters and are identified as L0 FoF groups, which further reduces the apparent fraction of eligible particles that end up in valid groups.}
    \label{fig:perf:sizes}
\end{figure}

The blue curve of Figure~\ref{fig:perf:sizes} shows the fraction of simulation particles eligible for the L0-FoF based on the KDE approach described above. These results are for the default simulation outlined in Equation~\ref{eq:default_params}, as is the case for all remaining figures in this section.

The most important observation is that at most $\about19\%$ of simulation particles are ever eligible for consideration. This represents a significant reduction in L0 processing, and makes the simulation much more efficient. Importantly, this not only reduces the total number of particles that must be considered, but also increases the fraction of considered particles that end up in groups compared to a naive implementation.

The green curve of Figure~\ref{fig:perf:sizes} shows the fraction of eligible L0 particles that end up in actual L0 groups. The shape of this curve is noteworthy. It peaks at $z\about3.5$, preceding the peak MAP formation rate in the simulation, before declining as the MAP formation rate winds down.

\begin{figure}
    \centering
    \includegraphics[width=0.85\linewidth]{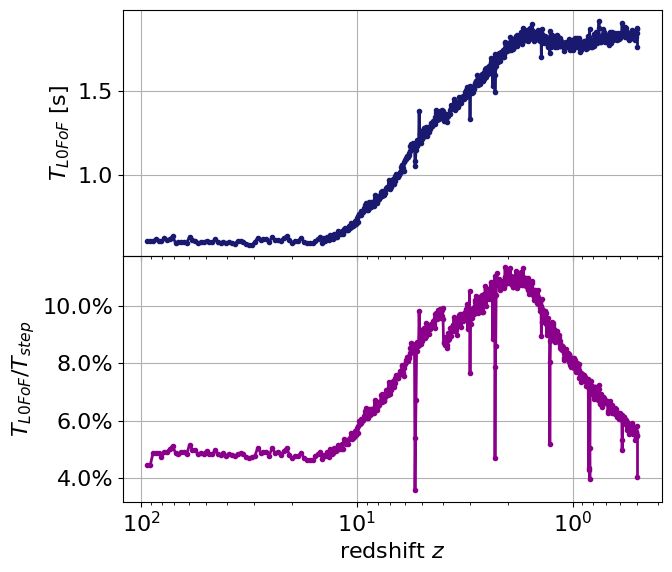}
    \caption{The top panel shows the execution time in seconds of the L0 FoF section of the code while the bottom panel shows the fraction of the time-step time spent performing the L0 FoF. I.e. it is the top panel divided by the total time for each time step.}
    \label{fig:L0_time}
\end{figure}

Figure~\ref{fig:L0_time} shows an example execution time of the L0 FoF, expressed both in absolute terms and as a fraction of the total time-step execution time.\footnote{This example is not canonical but instead reflects the version of \Abacus at the time of writing.} In absolute terms, the L0 processing time increases roughly linearly with decreasing redshift, reflecting the growth of matter clustering as the simulation evolves. A notable peak appears at $z\about2$, corresponding to the epoch of peak MAP formation (astrophysically, the peak of galaxy formation). Both the total step execution time and the L0 FoF time grow with clustering, and before $z\about2$ the L0 work grows faster as the simulation approaches peak MAP formation. After this epoch, however, the $\mathcal{O}(N^2)$ work of computing near-field gravitational forces grows faster than the L0 processing time, so the relative importance of the L0 FoF declines for the remainder of the simulation. As a result, the L0 FoF generally accounts for about 5\% of the time-step execution time, with a peak of $\about 12\%$ around $z\about2$. 

\begin{figure}
    \centering
    \includegraphics[width=0.85\linewidth]{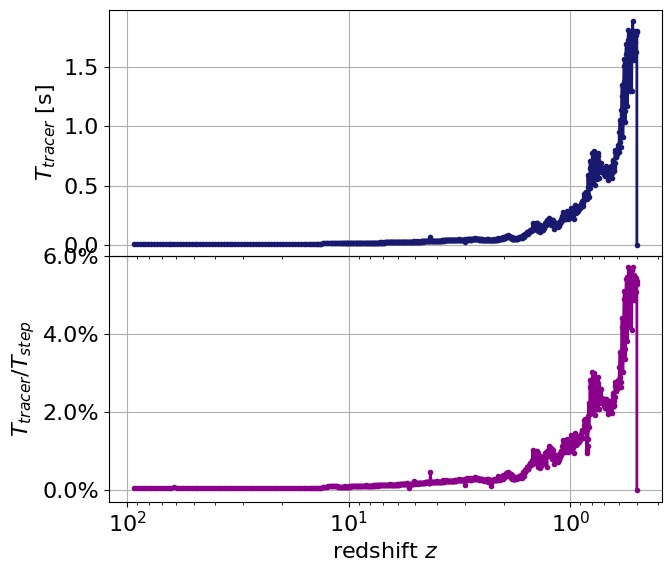}
    \caption{The top panel shows the execution time in seconds of the collision finding section of the code while the bottom panel shows the fraction of the time-step time spent calculating tracer collisions. I.e. it is the top panel divided by the total time for each time step.}
    \label{fig:ct_time}
\end{figure}

The tracer collision calculation has essentially the same performance characteristics as the L0 FoF, with the added advantages that it operates on an even smaller subset of particles (only the valid L0 particles) and is not strictly an FoF, which allows for better performance. For example, identifying accretions requires comparing only MAPs and shadows, at a cost of $\mathcal{O}(N_\mathrm{MAP} N_\mathrm{shadow})$. Empirically, we find that the collision-finding algorithm executes very quickly. Figure~\ref{fig:ct_time} shows the execution time of the tracer collision-finding code. This calculation takes at most $6\%$ of the total time-step execution time and, for the vast majority of time steps, far less ($\mathcal{O}(0.1\%)$). This confirms that the collision-finding step is relatively inexpensive.
The main takeaway is that MAP processing makes only a modest increase in the total execution time in this implementation of \Abacus. This overhead is driven by the L0 FoF needed to compute collisions, which is expedited by reusing the KDE estimate from the force calculation.

\section{MAP Tests and TNG300 Comparison}
\label{sec:results}
To assess MAPs performance, we made a comparison with the TNG300 \citep{nelson_illustristng_2021} simulation from the IllustrisTNG \citep{nelson_illustristng_2019} project. TNG300 is a state-of-the-art hydrodynamical simulation of a 300 Mpc cosmological box with $2500^3\about$ 16B dark matter particles, a particle mass of $\about4\times 10^7 \hMsun$, and the Planck 2015 \citep{planck_collaboration_planck_2016} cosmological parameters. This hydrodynamical simulation includes full galaxy formation and sub-grid physics (described in detail in \citealt{nelson_illustristng_2021}), including: primordial and metal-line radiative cooling in the presence of an ionizing background radiation field, stochastic star formation in the ISM above a density threshold, stellar feedback, supermassive black hole feedback, and the dynamical impact of an amplified primordial magnetic field under the assumption of ideal MHD.
The TNG300 simulation comes with down-sampled and dark-matter-only counterpart simulations. We run self-generated initial conditions that are in-phase (using the same white noise file) as the dark-matter-only counterpart simulation and compare the results to the $N_p=1250^3$ resolution simulation: TNG300-2. The initial conditions of the down-sampled simulations are exactly ``in-phase'' with those of the full-resolution version, differing only in particle mass. We choose a particle mass of $M_p= 1.71 \times 10^9\hMsun$ matching our own planned flagship simulation run using MAPs. This is closest in mass to TNG300-3 which is the $64\times$ down-sampled TNG run with $N_p=625^3$ particles giving a particle mass of $M_p=3\times10^9 \hMsun$. We will sometimes also compare this simulation for this reason. 

After running the matched initial conditions we are able to compare objects between the simulations---namely, galaxies from TNG300 and MAPs from the \Abacus implementation.
To compare the MAPs generated in \Abacus with the TNG300 baseline, we must match halos between the simulations and associate MAPs with equivalent TNG300 halos. We achieve this by associating each MAP with the dark matter halo closest to it in space, accounting for the size of each halo. Specifically, each MAP is matched to the halo with the minimum value of $\Delta \mathbf{x}/R_{\mathrm{200c}}$. We find empirically that this matching scheme gives reasonable results within the accuracy required for our tests.
The rest of this section begins with an assessment of the formation and evolution properties of MAPs, demonstrating that they reasonably recreate those expected for galaxies. The remainder compares key galaxy assignment metrics (HODs and correlation functions) with TNG300 to demonstrate that MAPs can generate a reasonable galaxy assignment model.

\subsection{MAP Formation and Evolution}
\label{sec:results:form}
In this section, we present the results of comparing the MAP positions generated with \Abacus to the galaxy locations from TNG300. We emphasize that the intent is to show that the hyper-parameters can be tuned to generate MAP catalogs that are reasonable (in the sense that they are consistent with a state-of-the-art hydrodynamical simulation). However, the resulting hyper-parameters are not inherently the ``correct'' choice. Instead, a particular choice of hyper-parameters corresponds to a choice of ``subgrid'' model and can be tuned to a particular application. This section seeks to demonstrate the tunability of the parameters and to provide a particular choice that can replicate the TNG300 catalog.

\begin{figure}
    \centering
    \includegraphics[width=0.85\linewidth]{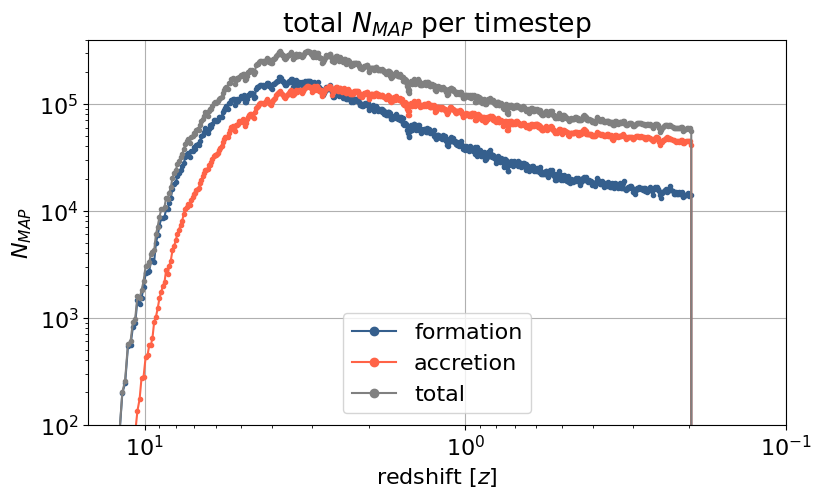}
    \includegraphics[width=0.85\linewidth]{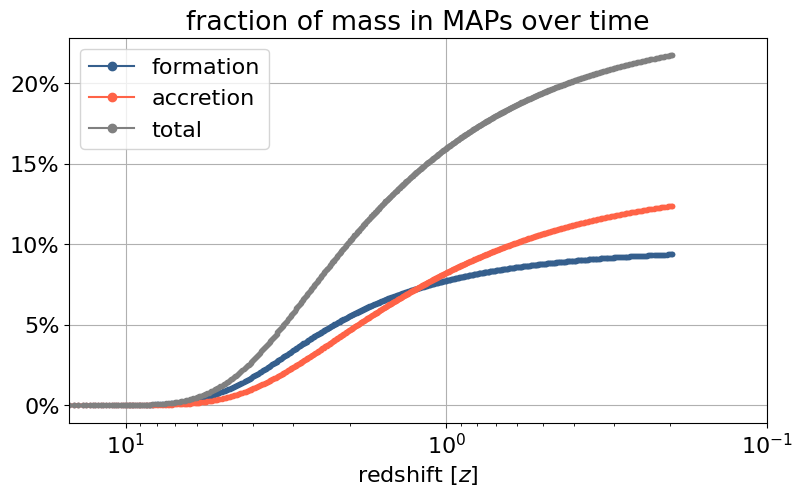}
    \caption{Formation and accretion rate of MAPs throughout simulation time. Top panel: the blue line shows the ``mass'' added through formation at each timestep, the orange line shows the ``mass'' added through accretion, and the gray line shows the total (sum of the two). Bottom panel: shows the integral of the top panel, i.e. the total formed and accreted ``mass'' up to that timestep.}
    \label{fig:masacq}
\end{figure}

One of the first tests of the validity of MAPs is that their formation history matches that expected for galaxies. \Fig{fig:masacq} shows the ``mass'' (more accurately, multiplicity) acquisition history of MAPs. That is, the relative importance of formation and accretion in creating and growing the size of MAPs. Note that we will use ``mass'' in quotes to refer to what is actually MAP multiplicity, to make smoother contact with the typical language of galaxy formation.

One of the first important diagnostic aspects of this figure is where MAPs first start forming. MAPs first begin forming at $z\about10$, with the formation rate approaching $\about 1/10$th of its peak value by about $z=6$. 
The total ``mass'' acquisition rate is also important. To the extent that MAP formation and accretion represent gas cooling and collapse into stars, this rate is roughly synonymous with the star formation rate. We find that it peaks at $z\about2$, consistent with the modern picture of galaxy formation history \citep{madau_cosmic_2014,somerville_physical_2015}. 
Finally, the fraction of tracers that end up in a higher-multiplicity object is around $22\%$, an important indicator that MAPs are neither over-formed nor over-accreted. Taken together, these observations demonstrate that MAPs accurately match the basic expectations for galaxy formation history, in terms of both formation and accretion rates and their relative importance at different epochs.

\begin{figure}
    \centering
    \includegraphics[width=1.\linewidth]{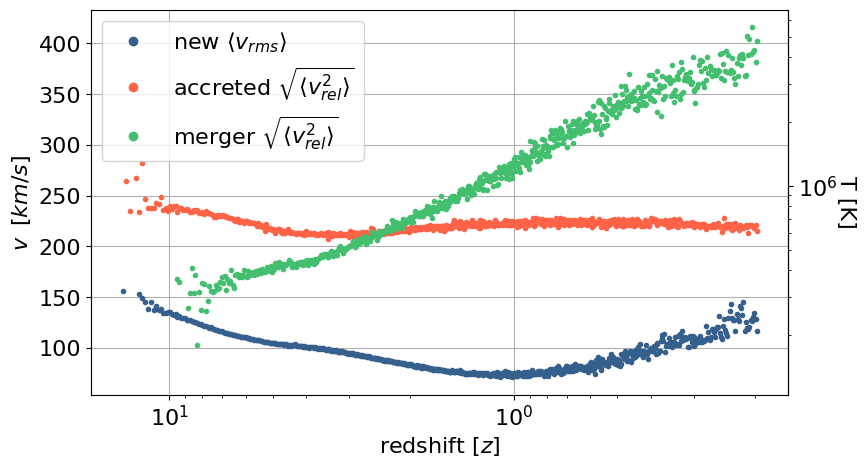}
    \caption{Relative velocities of MAPs undergoing the indicated type of collision. The blue line shows the average center-of-mass (COM) frame RMS velocity of all forming MAP groups at the indicated time step, i.e., $\vrms=\sqrt{\langle (v-v_{\mathrm{com}})^2\rangle}$. The orange line shows the RMS relative velocity of shadows with respect to the larger MAP onto which they accrete, for all accretion events at each time step. The green line shows the average relative velocity of merging MAPs. The left-hand $y$-axis shows velocities in units of km/s, while the right-hand axis shows the same speeds in terms of an equivalent temperature, defined as $T\equiv \frac{1}{2}m_p v^2/k_B$.}
    \label{fig:vel}
\end{figure}

Another significant aspect of the MAP formation history is the ``temperature'' of the interacting MAPs. Figure~\ref{fig:vel} shows the relevant relative velocities of MAPs in the indicated type of collision event.
The first feature of significance is that the relative velocity of accretion events is lower than that of mergers. This demonstrates that the algorithm is successfully identifying ``cold'' gas that is capable of further cooling into galaxies. The ``temperature'' of this cold gas is also important. From the figure we see that the accretion occurs at an equivalent temperature of $\mathcal{O}(10^6)\;$K. This is consistent with theoretical predictions for the temperature of gas accreting onto galaxies in the cold and hot modes \citep{van_de_voort_rates_2011,keres_how_2005}. Lastly, the accretion temperature is higher than the formation temperature, which indicates that we are indeed capturing a mass contribution from ``warmer'' gas, allowing us to approximately capture the warm gas that ultimately ends up in galaxies through cooling flows without explicitly modeling the cooling process.

In summary, the key indicators of the MAP formation history reasonably match theoretical expectations. With these basic expectations met, we can now begin comparing the halo-occupation statistics and spatial distribution of MAPs to TNG300 galaxies.

\subsection{Halo Occupation Distribution (HOD) Comparison}
\label{sec:results:HOD}
\begin{figure}
    \centering
    \includegraphics[width=0.7\linewidth]{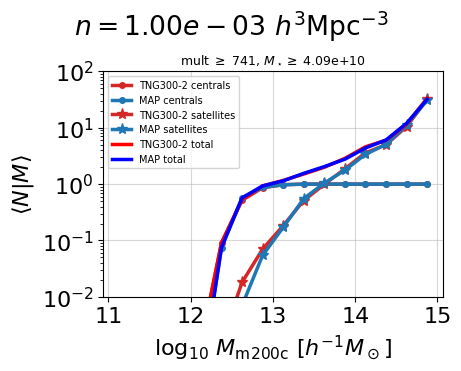}
    \includegraphics[width=0.7\linewidth]{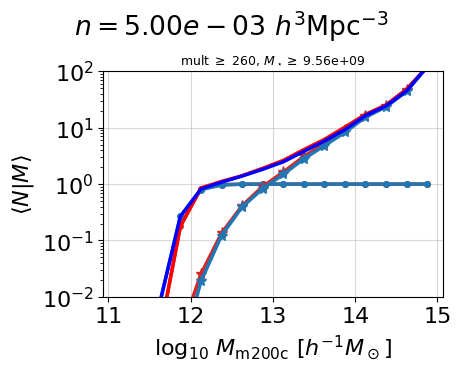}
    \includegraphics[width=0.7
    \linewidth]{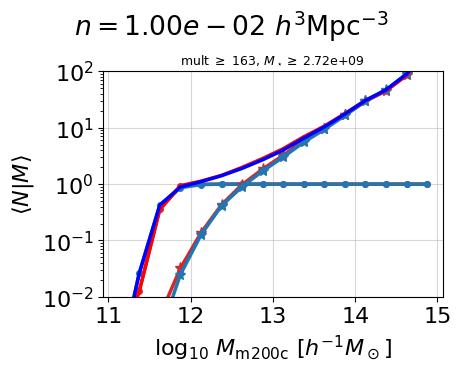}
    \caption{Comparison of HODs between TNG300 galaxies and MAPs. Each panel shows the HOD at a different total MAP/galaxy abundance, enforced with a minimum stellar-mass/multiplicity cutoff for TNG300 galaxies and MAPs, respectively. The bottom axis shows the mass of the parent halo and the left axis shows the expected number of galaxies of the given type for a halo of the given mass. Red corresponds to TNG300 while blue refers to MAPs. The light dotted lines show the expected number of central galaxies, the lighter starred lines show the expected number of satellites, and the solid color lines show the expected total number of galaxies/MAPs. The matches are very good, varying by less than $\about 5$\% in the plotted range.}
    \label{fig:HOD}
\end{figure}

One of the most important tests of MAPs is that they are able to reproduce the HODs of real galaxies. To this end we compare the HODs of TNG300 galaxies to those generated with MAPs. First, the MAPs were matched to dark matter halos as described earlier in this section. We then compare a stellar-mass-limited selection of galaxies from TNG300 to a multiplicity-limited sample of MAPs from \Abacus, matching the total abundance of each type of object. That is, we compare MAPs and TNG galaxies at matched abundances by using a cutoff in multiplicity and stellar mass, respectively. By comparing the HODs with different total abundances we are able to ensure that we are actually making a real comparison of the occupation statistics of differently sized halos rather than tuning the HOD curves to match by adjusting abundances.\footnote{While this approach allows us to make a better comparison between MAPs and TNG galaxies than simply comparing at a single abundance, it is not perfect; selections on MAP multiplicity and selections on TNG300 stellar mass turn out to not generate identical populations and this can be the source of discrepancies in observables. Despite this, we find that we are able to make the desired comparisons.}

Figure \ref{fig:HOD} shows the number of galaxies or MAPs in each halo as a function of halo mass; i.e. the predicted halo-occupation distribution. We see that there is quite a good match between the halo occupations of MAPs and galaxies, over the entire range of halo masses, not only in the onset of central galaxies but in the propensity to have satellites. We also importantly see that we are able to recover the low occupation rates in small halos, which is critical for capturing smaller observation targets such as emission line galaxies (ELGs). This gives us confidence that MAPs are reasonably tracking the opportunities of galaxies (or their subhalos) to orbit in larger halos as satellites.

These results indicate that the MAPs reproduce realistic halo occupation statistics. This is important evidence that MAPs are a faithful representation of galaxy locations. Given that the MAPs occupy halos in a reasonable manner, the next step is to see that their spatial distribution is comparable.

\subsection{Correlation Function Comparisons}
\label{sec:results:corr}
\subsubsection{Real Space Correlation Functions}
\label{sec:results:corr:real}
\begin{figure}
    \centering
     \includegraphics[width=0.99\linewidth]{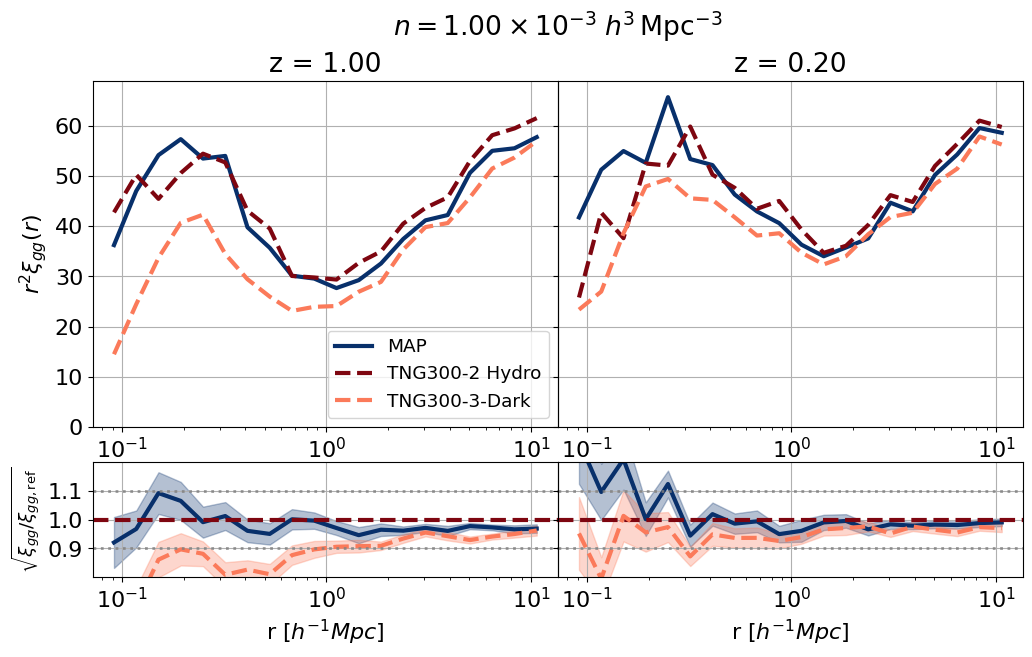}
    \includegraphics[width=0.99\linewidth]{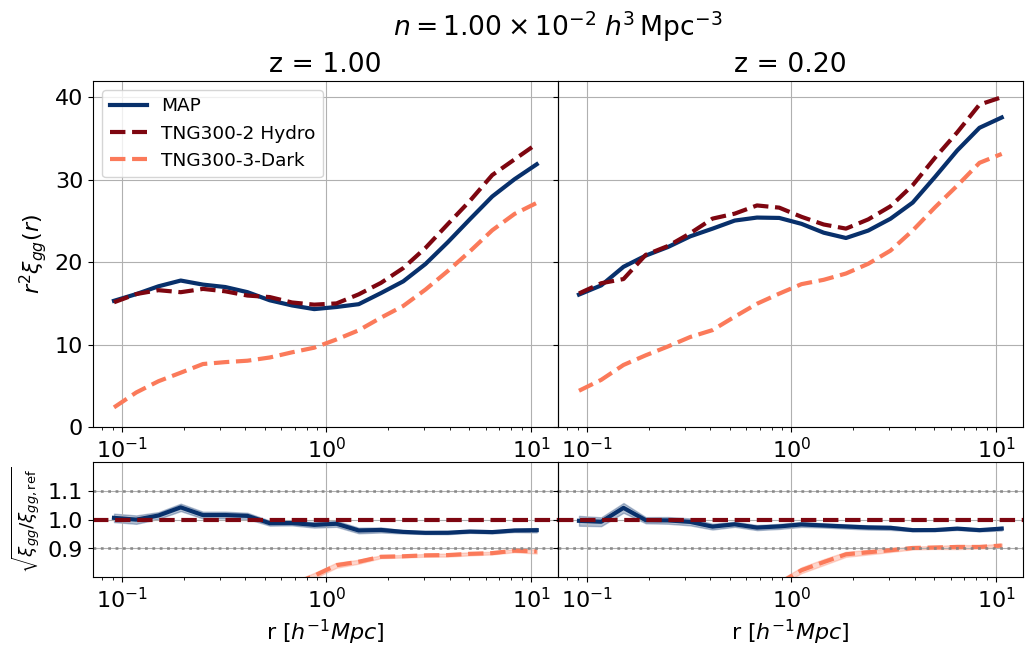}
    \caption{The MAP auto-correlation functions for multiplicity-limited MAPs (blue) and stellar-mass limited IllustrisTNG galaxy (red) samples, at the matched number densities of $Fig [\ref{fig:HOD}]$. The TNG300-2 hydro samples are abundance matched with stellar mass cuts while the TNG300-3 dark matter only samples are abundance matched with cuts on `$M_{peak}$'. The top-panels show the auto-correlations while the bottom panels show the bias. Because auto-correlations scale with the square of the bias, the bias is expressed as $\sqrt{\xi_{gg,\mathrm{MAP}}/\xi_{gg,\mathrm{TNG}}}$. Each row shows a different abundance. 
    In all cases, the correlations have been scaled by separation $r$-squared for visualization.}
    \label{fig:auto}\label{fig:xi}
\end{figure}

The curves in Figure~\ref{fig:xi} show the auto-correlation functions of MAPs (blue) and TNG300 galaxies (red) at two of the same matched abundances shown in Figure~\ref{fig:HOD}. We see that the correlation functions match within $\lesssim 10\%$ bias down to small scales. We note that these differences are mostly comparable to the differences between TNG300 simulations of different mass resolution. The TNG300-3 dark-matter-only simulation (which is most comparable in mass resolution and physics to ours) tends to have slightly lower clustering and does not reproduce the clustering well at higher abundances. MAPs have a similar tendency to show slightly lower clustering.

There are a number of important indicators that the MAPs are successfully tracking the TNG300 galaxy locations. In particular, the curves agree at trans-halo scales ($\lesssim 0.3-3\;\hMpc$), which is one of the most important scales at which we seek to address the systematics of HODs. These trans-halo scales are a problem for typical empirical HOD models, as those results are sensitive to how the halo-finding algorithm deblends close density peaks. We also see a peak in the correlation functions at $<1\;\hMpc$, indicating the scale of the halo diameters. Both curves exhibit the same behavior here, indicating that MAPs are handling halo mergers well. This represents another improvement over HOD models, which often fail this test.

Collectively, there is close agreement between the TNG300 and MAP two-point correlation functions, but some differences remain. 
As noted above, there is a degree of bias which exceeds $10\%$ at small scales, especially for the lower-abundance sample. 
These discrepancies are expected and arise from a number of understood reasons that are important to explain. First, abundance matching with cuts on MAP multiplicity and TNG300 stellar mass need not make identical populations. There is no a priori reason to think that the MAP multiplicity would correlate with the features of assembly bias in exactly the same way as stellar masses. E.g., the MAP multiplicity could correlate more closely with halo concentration. In this case, abundance matched samples can have slightly different clustering purely from this effect. True population matching would require untangling these relationships. 

Second, the MAP formulation does not include certain ``sub-grid'' physics such as feedback, which noticeably impact matter clustering. In particular, AGN feedback is well known for suppressing matter clustering by up to $\about20\%$ at scales of $\about 0.1$--$7\;\hMpc$ depending on the reference \citep{grandis_determining_2024,delgado_predicting_2023,hernandez-aguayo_millenniumtng_2023}. Since the MAP method does not incorporate feedback, we automatically expect discrepancies in the clustering at small scales, with MAPs tending to be more clustered. Interestingly, \citet{hernandez-aguayo_millenniumtng_2023} shows that the suppression of clustering in TNG300 is particularly strong compared to TNG100 and MTNG740, meaning we are comparing MAPs to a simulation where this effect is especially pronounced. Nonetheless, the absence of feedback in the MAP simulation means that the MAP correlation functions will never be expected to match exactly; however, the bias can be small, as shown in Figure~\ref{fig:xi}, and there are a growing number of methods being developed to incorporate baryonic effects into power spectra from dark-matter-only simulations. 

For example, Bacco \citep{arico_bacco_2021} is a neural network emulator that can incorporate baryonic effects into the non-linear matter power spectrum. More fundamentally, because we have the full merger history of MAPs, there is an opportunity to impose a semi-analytic formation model \citep[e.g.,][]{lacey_unified_2016,henriques_galaxy_2015,cole_recipe_1994} on their merger trees and generate mock galaxy catalogs from the results, as is typically done with subhalos. In all cases, this comparison between MAPs and TNG300 galaxies shows that the merger trees generated from MAPs serve as a better basis for these next-step approaches than traditional dark-matter-only simulations with HODs. This is discussed in more detail in Section~\ref{sec:results:assemblybias}.

In summary, these results
show that MAPs are able to recreate the galaxy distribution of TNG300, up to discrepancies arising from selection effects and the absence of certain sub-grid physics. This demonstrates that accurately following the locations of halo cores and galaxies primarily requires resolving gravity and tracking densities, and can be approximated without hydrodynamics, as has also been shown in previous work such as \citep{korytov_modeling_2023,vitorio_exploring_2025}.

\subsubsection{Halo-scale correlation functions}
\label{sec:halo_wise_corr}
\begin{figure}
    \centering
    \includegraphics[width=0.495\linewidth]{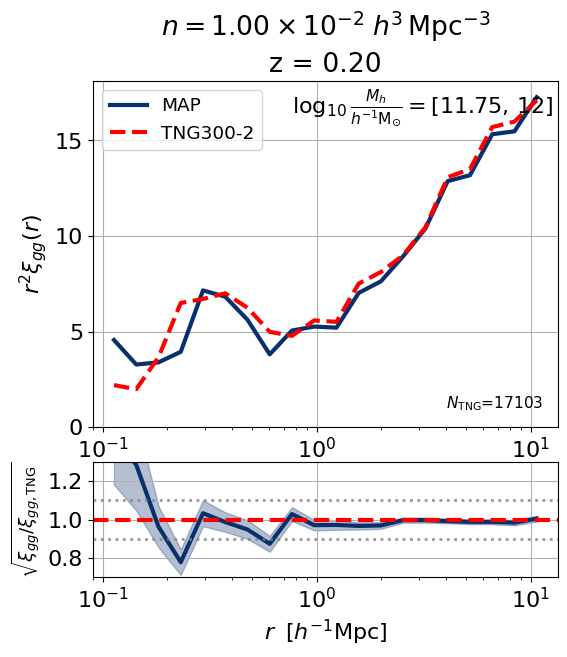}
   \includegraphics[width=0.495\linewidth]{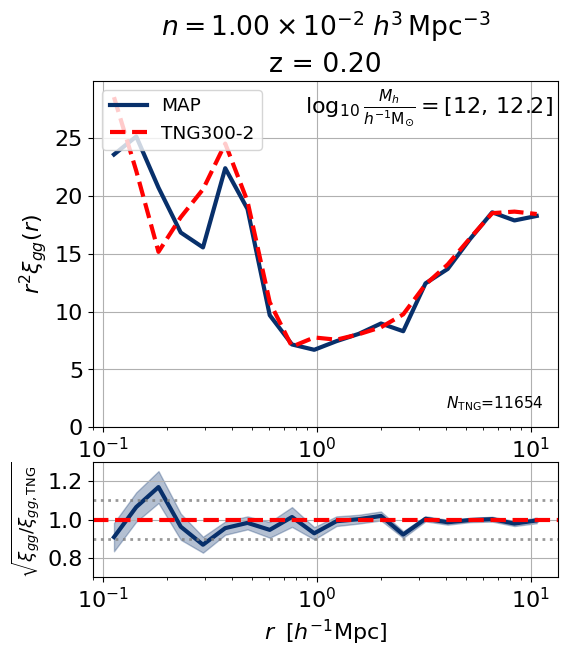}
   \includegraphics[width=0.495\linewidth]{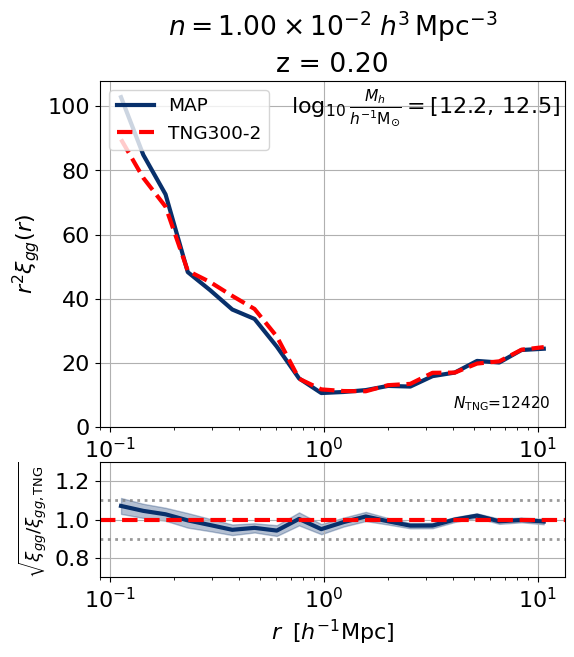}
   \includegraphics[width=0.495\linewidth]{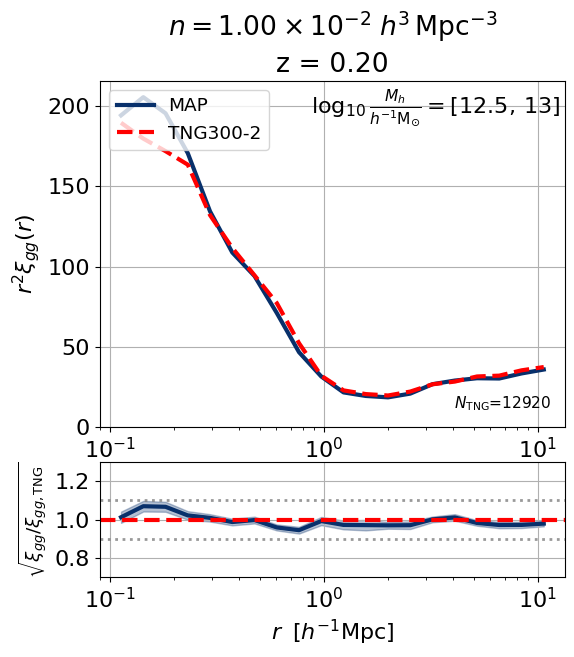}
   \includegraphics[width=0.495\linewidth]{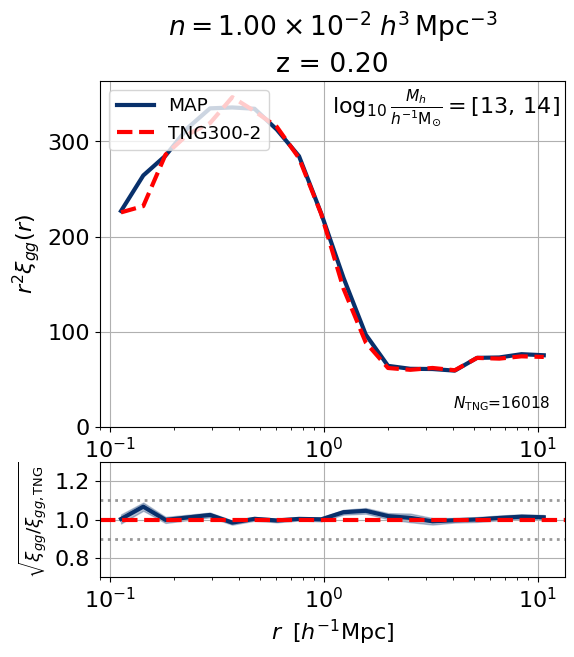}
   \includegraphics[width=0.495\linewidth]{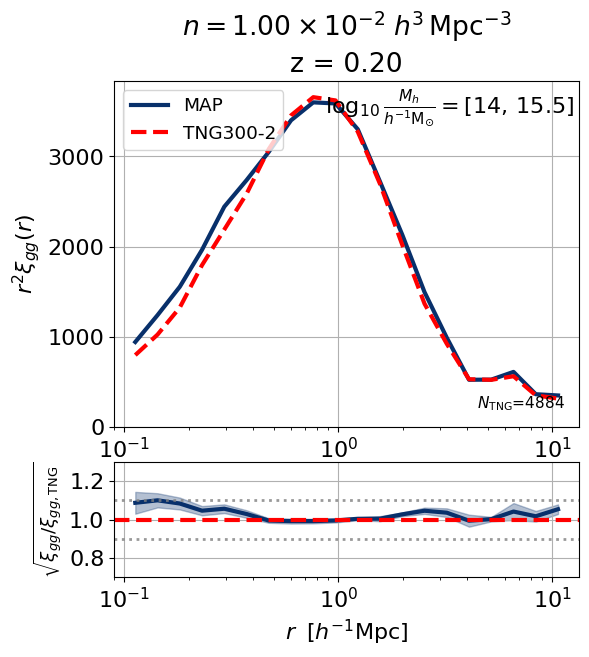}
    \caption{Auto-correlation functions of TNG300 galaxies (red) and MAPs (blue) for objects residing in halos of varying mass. 
    Each panel shows correlation functions for objects in dark matter halos within the indicated mass range. The curves were generated by first applying a stellar-mass/multiplicity cutoff to obtain a matched abundance of $n=1\times10^{-2}\;\ihMpcC$, after which the resulting objects were matched to dark matter halos using the procedure outlined in Section~\ref{sec:results}. The curves show very good agreement
    demonstrating that the MAPs are not only residing in the right halos, but are successfully tracing the internal distribution of galaxies within halos.
    }
    \label{fig:xi_halo}
\end{figure}

While the previous section compared MAP/TNG300 galaxy correlation functions across the full simulation volume, it is worth comparing the statistical distribution of MAPs and TNG300 galaxies in more targeted subsamples. Since the majority of halos are small to medium-sized, it would be possible to achieve reasonably well-matching correlation functions in the full volume simply by accurately capturing the central galaxies of small and medium-mass halos. To ensure that the distribution of MAPs matches the target galaxy distribution across halos of different sizes---particularly in the rare, very massive halos---we also compare correlation functions of populations of objects living in halos of varying mass. Figure~\ref{fig:xi_halo} shows the auto-correlation functions of MAPs and TNG300 galaxies, now separated into populations residing in halos of different mass ranges. Each curve shows the correlation function of MAPs/TNG300 galaxies living in dark matter halos within the indicated mass range. The halo matching was performed using the same procedure outlined in Section~\ref{sec:results:HOD}. This figure shows results for the highest abundance threshold of $n=1\times10^{-2}\;\ihMpcC$. 

Figure~\ref{fig:xi_halo} shows quite good agreement between the correlation functions across halo mass ranges. Small halos, with mostly only central galaxies, predominantly only have a two-halo term which is reasonably well matched, while the larger halos, containing satellites, also have strong clustering signals at sub $\about1\hMpc$ scales which MAPs are also able to reproduce. 
Importantly, this demonstrates that MAPs are able to accurately reproduce the galaxy populations of large, rare clusters and are not merely recovering the central galaxies of intermediate-mass halos.

These results further demonstrate that the distribution of MAPs within large halos matches that of TNG300 galaxies, and therefore that the correlation functions from the full simulation volume are consistent on a per-halo basis. We can thus conclude that the MAP algorithm can be tuned to generate a population of MAPs that accurately reconstruct galaxy positions.

\subsubsection{Redshift Space Correlation Functions}
\label{sec:results:corr:rsd}
\begin{figure}
    \centering
    \includegraphics[width=0.55\linewidth]{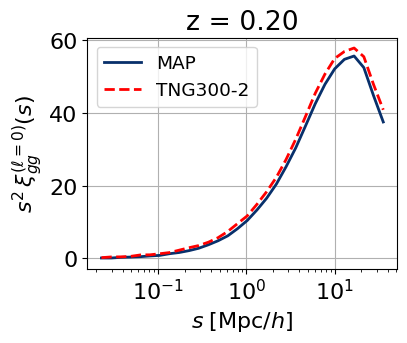}
    \includegraphics[width=0.55\linewidth]{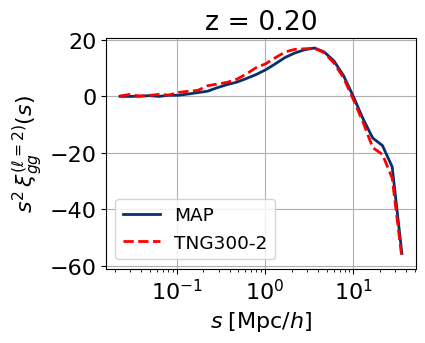}
    \includegraphics[width=0.55\linewidth]{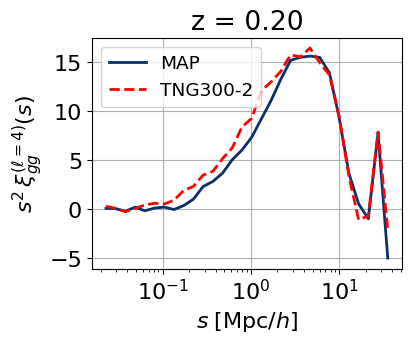}
    \caption{Comparison of redshift-space correlation functions of multiplicity-limited MAP sample and stellar-mass limited TNG galaxy samples for an abundance of n=$1 \times10^{-2} \ihMpcC$. The panels show the first three even multipoles ($\ell=0,2,4$) of the projected correlation function $\xi(s,\mu)$ for TNG galaxies (red dashed-line) and MAPs (blue solid line) respectively. We once again see decent agreement between the distributions, not only re-affirming that the MAPs are spatially reconstructing the TNG galaxy distribution but that they can be made to re-create RSD measurements. }
    \label{fig:xi_z}
\end{figure}

\begin{figure}
    \centering
    \includegraphics[width=0.85\linewidth]{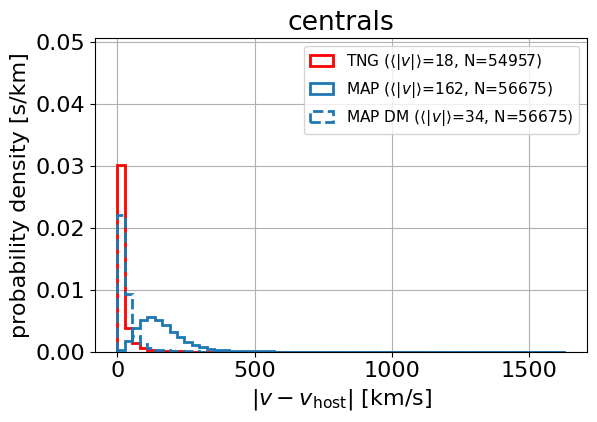}
    \includegraphics[width=0.85\linewidth]{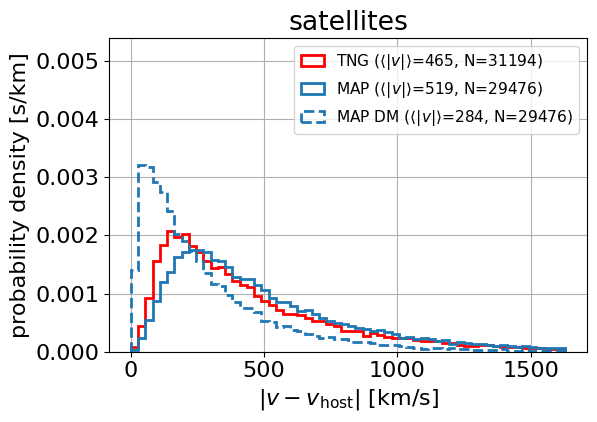}
    \caption{Comparison of TNG and MAP velocities with and without correction. The solid red curves show histograms of the TNG galaxy velocities (in the frame of their host halo), while the solid blue curves show the same thing for the MAP velocities. The dashed blue curves show the MAP velocities after correction using their velocity relative to the local dark matter. For central galaxies, the correction brings the MAP and TNG velocity distributions into agreement, whereas for satellites it incorrectly sharpens the peak of the distribution. This indicates that the correction based on the local dark matter velocity is appropriate for centrals but not for satellites.}
    \label{fig:vel_comp}
\end{figure}

Another critical aspect of MAPs is their velocities, which are important for reconstructing redshift-space distortions (RSD). The same properties that allow MAPs to accurately settle into potential wells also make them hotter (higher velocity dispersion) than galaxies in hydrodynamical simulations which experience genuine dynamical friction. Consider a halo with an isothermal-sphere density distribution: as a MAP settles toward the center, its orbital energy decreases but its velocity stays constant, since the circular velocity of an isothermal sphere is independent of radius. Galaxies in hydro-sims, in contrast, largely track the velocity of the local matter, so MAPs will have somewhat higher velocities. \Fig{fig:vel_comp} shows this. The solid red lines are histograms of TNG galaxy velocities in their host halo frame, and the solid blue lines are the same for the MAP velocities. For both central and satellite galaxies, the MAPs are somewhat hotter than the TNG galaxies.

Due to this fact, we have implemented a correction using the environmental properties tracked for each MAP. Each MAP stores its velocity relative to a KDE estimate of the average velocity of the local dark matter, $\mathbf{v}_{\rm rel}=\mathbf{v}_{\rm DM}-\mathbf{v}_{\rm MAP}$. We can therefore estimate the local dark matter velocity as $\mathbf{v}_{\rm DM}=\mathbf{v}_{\rm MAP}+\mathbf{v}_{\rm rel}$. For central galaxies this gives an accurate reconstruction of the velocity. \Fig{fig:vel_comp} shows the accuracy of this estimate: the corrected velocities match those of TNG much better and give nearly identical velocity dispersions. MAP satellite velocities match more closely in the first place, but the correction works less well because TNG satellite velocities do not track the local matter velocity as closely. 

This correction provides a basis for comparing the redshift-space clustering of TNG300 galaxies and MAPs. \Fig{fig:xi_z} shows the projected correlation function and the first three even multipoles of $\xi_{gg}(s)$ in redshift space. The redshift-space correlation functions of MAPs and TNG300 galaxies match reasonably well, indicating that the corrected MAP velocities approximate those of TNG300 galaxies. 
Although the MAP peculiar velocities are not an exact match to TNG300, this demonstrates the basis for an RSD analysis.

In short, MAP peculiar velocities are hotter, particularly for centrals, but can be corrected using the environmental measurement $\mathbf{v}_{\rm rel}$. This allows MAPs to reconstruct RSD measurements to reasonable accuracy. The full correction procedure remains a direction for future investigation.

\subsection{Assembly Bias}
\label{sec:results:assemblybias}
\begin{figure}
    \centering
    \includegraphics[width=0.8\linewidth]{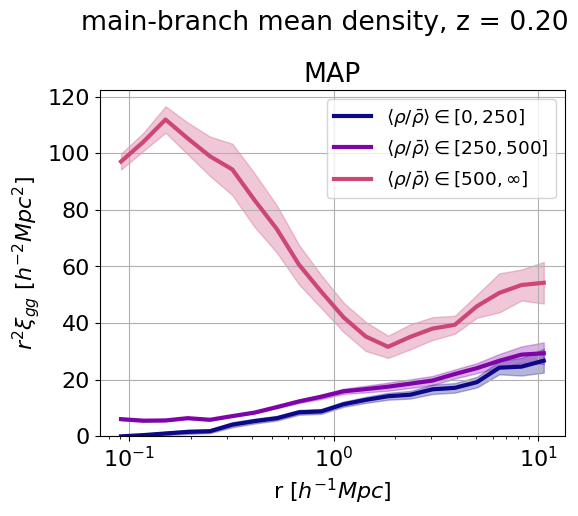}
    \caption{Auto-correlation functions of MAPs in the $1\times10^{-2}\ihMpcC$ sample separated by their mean environmental density along their primary branch. In other words, this describes the environment the MAP has spent its time in. 
    We see that populations of MAPs that have spent more time in high density environments (naturally) have higher clustering. This highlights the fact that the \MapLog{} tracking of the MAP history/environment provides immediate access to very good predictors of clustering.}
    \label{fig:xi_mrg}
\end{figure}

In the previous section, MAP samples were constructed by applying multiplicity cutoffs to match a desired abundance (as in \Fig{fig:HOD}), implicitly assuming that MAP multiplicity is the primary basis for defining different MAP samples. However, it is not necessary that a galaxy sample be predicted by MAP multiplicity alone. In reality, the formation history of galaxies biases their spatial distribution, and so populations of galaxies originating from different environments and formation histories may have different correlation functions. Indeed, observational measurements have shown that galaxy populations varying in color, morphology, and other properties exhibit different clustering \citep[see e.g.,][]{collaboration_desi_2024,zehavi_luminosity_2005}. These effects can be captured in MAPs through their merger histories.

As MAPs form, their merger and environmental histories are tracked, providing insight into the details of their formation. Using the \MapLog{} describing this history, we can construct distinct populations of MAPs and compare their correlation functions. \Fig{fig:xi_mrg} shows one such example, presenting the auto-correlation of MAPs separated into populations according to the average environmental density they experienced along their main branch. We see that populations of MAPs that have spent more cumulative time in dense environments are (naturally) more clustered. This shows how the \MapLog{} gives immediate access to an important predictor of clustering. 

\begin{figure}
    \centering
    \includegraphics[width=0.8\linewidth]{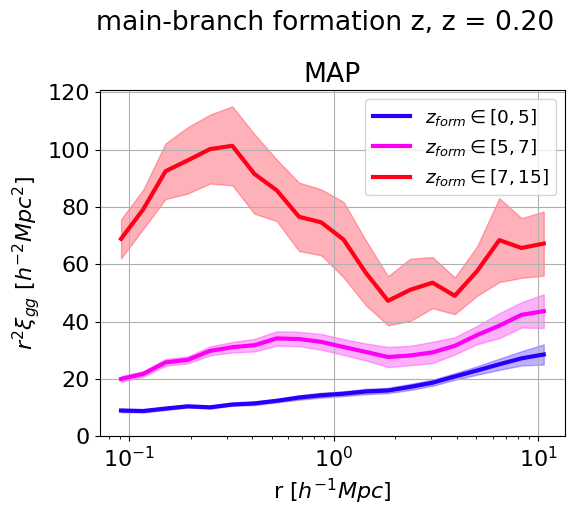}
    \caption{Auto-correlation functions of MAPs in the $1\times10^{-2}\ihMpcC$ sample, separated by formation time. We see that populations of MAPs which formed at early redshift are noticeably more clustered, with a distinctly enhanced one-halo term. The much higher clustering illustrates that objects which form earlier are in denser environments and therefore have high clustering which will particularly express itself at and below trans-halo scales where the density of the environment is significant. This once again illustrates how the formation history of MAPs is an important property that can be integrated into the semi-analytic formation model that generates a mock galaxy catalog. }
    \label{fig:xi_tf}
\end{figure}

\Fig{fig:xi_tf} shows the auto-correlation of MAPs separated by their formation redshift. MAPs that formed earlier are noticeably more clustered and additionally exhibit a strongly enhanced one-halo term. This arises because earlier-forming objects tend to form in denser regions, where the enhanced clustering is concentrated on the characteristic scales of those dense environments, namely below trans-halo scales.

Both of these results highlight that the merger history of MAPs is an important aspect of their interpretation and can serve as a component of the semi-analytic galaxy formation model used to generate mock galaxy catalogs from MAPs. As discussed in Section~\ref{sec:results:corr}, there are multiple aspects of MAPs that make them improved inputs for semi-analytic galaxy formation models. Exploiting this merger history information is an important direction for future work using MAPs to generate mock galaxy catalogs.

\section{Conclusion}
\label{sec:summary}

In this paper, we have introduced MAPs as a novel approach to address the challenges of generating mock galaxy catalogs from $N$-body simulations. In this framework, the simulation begins with massless shadow particles tracing every dark matter particle in the simulation. These shadows then collide in halo cores to form MAPs, which can then evolve according to ideas from semi-analytic galaxy formation theory. By tracking and evolving the MAPs on the fly in this way, we find that we can combine the benefits of history-space and phase-space-based finders to make robust catalogs that can reproduce the clustering of hydrodynamical simulations.

By representing high-density peaks with a single merged particle we avoid the complications from shot noise and tidal disruption that can exist in halo/subhalo methods. Additionally, because we follow MAPs through time we never need to disentangle overlapping density peaks or tidally distorted structures in a single snapshot. This also avoids the need to perform full halo segmentations, which can blur trans-halo scales in the clustering.

On the other hand, this merging procedure in combination with the fact that MAPs are massless allows them to maintain higher velocities as they settle into halo centers. For this reason, MAP velocities were found to be hotter than TNG300 galaxies in the comparison done in section \ref{sec:results:corr:rsd}. However, more accurate velocities can be reconstructed using the local dark matter for velocities for centrals. A full velocity reconstruction procedure remains the subject of future study. 

In terms of computational requirements, MAPs require only moderately more processing than a standard $N$-body simulation in the \Abacus framework. Shadows are encoded implicitly by a flag in each particle's auxiliary struct, so only newly formed MAPs are introduced as additional particles, increasing the total particle count by only $\about0.21$--$0.42\%$. Moreover, the additional FoF processing can be hidden in the near-field force calculation, limiting the impact on the time-step execution time to about 6\%, and typically only $\about0.1\%$. This makes the method practical for the $\mathcal{O}(1)\,\hGpc$ volumes with $\mathcal{O}(10^9)\,\hMsun$ mass resolution needed for flagship simulations that can support upcoming surveys.

With regard to data products, the \MapLog{} provides the ability to unambiguously track the merger and environmental history of MAPs, giving the opportunity for additional post-processing. Semi-analytic formation models applied to these merger trees can be used to improve the galaxy catalog model, mimic observed galaxy populations, integrate color distinctions, and address assembly bias. Plans also include running flagship simulations using optimized \Abacus-MAP integration and further refining simulation parameters and performance.

Another possibility is to revisit the ``massless'' aspect of MAPs. Though baryons account for a small fraction of the matter in the universe (thus making our massless approximation possible), their mass is not zero. One could imagine having shadow particles with a mass of a few \% of the dark matter particle mass, so that when we form a new MAP, we introduce a new particle to the simulation with a mass similar to that of a dark matter particle. This would have the advantage of capturing baryonic effects more fully, but it has some significant shortcomings. For one, the collisions would move mass instantaneously, which could have consequences. Moreover, when multiplicities exceed a few hundred, one would have a single heavy particle, which would trigger mass segregation effects and other instabilities in which dark matter particles could start to orbit the heavy MAP. This is not necessarily wrong (as it is what happens with stellar galaxies), but it does require faith in the dynamics. In this first paper, we have taken the conservative approach of maintaining a ``pure'' dark-matter-only simulation by having MAPs be massless, but MAPs could be made to have mass if implemented appropriately.

All in all, MAPs represent a novel approach to generating mock galaxy catalogs that is scalable and designed to address some of the systematic problems in existing techniques. We hope to use this framework for the analysis of future cosmological surveys.

\section*{Acknowledgements}
We thank Lehman Garrison, Helen Shao, Benedikt Diemer, Akum Gill, Boryana Hadzhiyska, Calvin Osinga, Catherine Miller, Joe DeRose, Willem Elbers, Sownak Bose, and Hanyu Zhang for useful conversations. We thank Lehman Garrison and Helen Shao for their contributions to the AbacusAurora project, which provided the environment for expanded testing of these algorithms. We thank Adrian Pope of ALCF for his guidance.

This material is based upon work supported by the U.S. Department of
Energy, Office of Science, Office of Advanced Scientific Computing Research, Department of
Energy Computational Science Graduate Fellowship under Award Number(s) DE-SC0023112 (ACJ.) 
DJE’s contributions were supported by U.S. Department of Energy grant DE-SC0007881 and as a Simons Foundation Investigator.
An award of computer time was provided by the U.S. Department of Energy’s (DOE) Innovative and Novel Computational Impact on Theory and Experiment (INCITE) Program. This research used resources from the Argonne Leadership Computing Facility, a U.S. DOE Office of Science user facility at Argonne National Laboratory, which is supported by the Office of Science of the U.S. DOE under Contract No. DE-AC02-06CH11357.

Claude generative AI \citep{anthropic_claude_2026} was used to assist with grammar/clarity improvements for this manuscript. All substantive content originates from the authors. Claude was also used to make visualizations in python. The code for all of the visualizations shown in this paper was originally written by the authors and has been reviewed after any edits by Claude.  The authors have reviewed and edited all output and take full responsibility for the final text and figures.

Software: \texttt{illustris\_python}: \citep{nelson_illustristng_2021}, \texttt{pycorr} with \texttt{Corrfunc} engine: \citep{sinha_corrfunc_2019,sinha_corrfunc_2020}, \texttt{NumPY} \citep{van_der_walt_numpy_2011}, \texttt{matplotlib} \citep{hunter_matplotlib_2007}, \texttt{ASDF}\citep{greenfield_asdf_2015}, \texttt{astropy} \citep{the_astropy_collaboration_astropy_2018}, \texttt{Numba} \citep{lam_numba_2015}, \texttt{SciPy} \citep{virtanen_scipy_2020}, and \texttt{Globus} \citep{foster_globus_2011,allen_software_2012}. 

%%%%%%%%%%%%%%%%%%%%%%%%%%%%%%%%%%%%%%%%%%%%%%%%%%

\section*{Data Availability}
All generated data including MAP catalogs, clustering measurements, analysis results, etc. are available upon request. The direct simulation results are much larger but also available upon reasonable request.

%%%%%%%%%%%%%%%%%%%% REFERENCES %%%%%%%%%%%%%%%%%%

% The best way to enter references is to use BibTeX:

\bibliographystyle{mnras}
\bibliography{references} 

%%%%%%%%%%%%%%%%%%%%%%%%%%%%%%%%%%%%%%%%%%%%%%%%%%

%%%%%%%%%%%%%%%%% APPENDICES %%%%%%%%%%%%%%%%%%%%%

%\appendix

%\section{Halo-Wise Correlation Functions}
%\label{app:halowise_xi}

%%%%%%%%%%%%%%%%%%%%%%%%%%%%%%%%%%%%%%%%%%%%%%%%%%

% Don't change these lines
\bsp	% typesetting comment
\label{lastpage}
\end{document}